\documentclass[aps, pra, reprint, superscriptaddress, longbibliography ]{revtex4-2}

\usepackage{amsmath,amssymb}
\usepackage{graphicx}
\usepackage{bm}
\usepackage{braket}
\usepackage{xcolor}
\usepackage{booktabs}
\usepackage{pgfplots}
\usepackage{tikz}
\usetikzlibrary{quantikz2}

\usepackage{listings}
\lstdefinestyle{qecmain}{
  language=Python,
  basicstyle=\ttfamily\small,
  keywordstyle=\bfseries,
  commentstyle=\itshape,
  numbers=left,
  numberstyle=\tiny,
  numbersep=4pt,
  xleftmargin=1.2em,
  frame=tb,
  framerule=0.35pt,
  breaklines=true,
  breakatwhitespace=false,
  showstringspaces=false,
  columns=fullflexible,
  keepspaces=true,
  tabsize=4,
  captionpos=b,
  aboveskip=6pt,
  belowskip=6pt
}

\usetikzlibrary{
    arrows.meta,
    positioning,
    calc,
    patterns,
    backgrounds,
    fit,
    shapes.geometric
}

\usepgfplotslibrary{groupplots, statistics, fillbetween }
\pgfplotsset{compat=1.18}

\usepackage[ colorlinks=true, citecolor=blue, linkcolor=blue, urlcolor=blue ]{hyperref}

\begin{document}
\title{Benchmarking Measurement-Based and Measurement-Free Quantum Error Correction: Logical Correctness, 
       Hardware Performance, and Fault Sensitivity}
\author{Pradip Bhattarai}
\email[Co-corresponding author: ]{pradip.bhattarai@siu.edu}
\author{Sangchul Oh}
\email[Co-corresponding author: ]{sangchul.oh@siu.edu}
\affiliation{School of Physics and Applied Physics,
Southern Illinois University Carbondale,
Carbondale, Illinois 62901, USA}
\date{\today}

\begin{abstract}
Measurement-based (MB) quantum error correction employs syndrome measurements and classical feed-forward, 
whereas measurement-free (MF) recovery uses syndrome-conditioned coherent operations. We experimentally 
benchmark both approaches using three-qubit repetition and nine-qubit Shor codes on IBM superconducting 
processors.  For the three-qubit codes, MB achieves higher aggregate population fidelity, while the angular 
bit-flip fidelity difference is not statistically resolved. For the nine-qubit Shor code, conventional Exact 
MF achieves mean population and full-state fidelities of $0.8435$ and $0.6125$, compared with $0.7881$ and 
$0.5459$ for MB, respectively, in separate hardware campaigns. In an independent six-state, 
single-error-location benchmark, decode-first MF increases mean full-state fidelity from $0.6359$ to $0.8529$ 
relative to conventional Exact MF, while reducing CZ count by $76.03\%$ and transpiled circuit depth by 
$69.22\%$. Within this benchmark, fidelity gains associated with recovery ordering exceed the corresponding 
MB--MF differences. Ideal recovery controls and circuit-level fault analysis distinguish logical correctness, 
population agreement, full-state preservation, and fault tolerance. Although hardware and compilation 
differences preclude an architecture-only causal interpretation, these results highlight recovery ordering as 
a key design consideration for hardware-efficient terminal logical recovery.
\end{abstract}
\maketitle

\section{Introduction}
Quantum error correction (QEC) protects quantum information through redundant encoding and syndrome extraction 
without directly measuring the logical state~\cite{Shor1995,Steane1996,Gottesman1997,Terhal2015}.
Fault-tolerant quantum computation requires logical error suppression while controlling the physical and 
operational overhead of repeated correction cycles~\cite{Fowler2012,Campbell2017,Bravyi2024,Acharya2025}.
Superconducting processors provide an experimentally accessible platform for investigating these
tradeoffs~\cite{Devoret2013,Martinis2015}. Experiments have demonstrated repetitive error detection,
quantum memories, and repeated correction with real-time 
feedback~\cite{Kelly2015,Ofek2016,Krinner2022,Acharya2023,Sivak2023,Sundaresan2023}, as well as real-time 
fault-tolerant recovery on trapped-ion processors~\cite{RyanAnderson2021}. Nevertheless, recovery operations 
themselves introduce additional physical resources and opportunities for errors, making their implementation 
central to QEC performance.

Conventional measurement-based (MB) QEC extracts syndromes through intermediate measurements and uses classical
processing to determine the correction. Although Pauli- and Clifford-frame techniques can mitigate
control latency~\cite{Chamberland2018}, measurements, resets, and physical conditional operations may 
introduce additional overhead. Measurement-free (MF) recovery instead retains syndrome information coherently 
and implements syndrome-conditioned unitary corrections, exchanging dynamic-control operations for 
coherent-circuit resources rather than eliminating recovery costs.  Related approaches include continuous
feedback~\cite{Ahn2002,Sarovar2005,Kerckhoff2010}, bosonic and bias-preserving 
encodings~\cite{Mirrahimi2014,Puri2020,Lescanne2020,Darmawan2021,Guillaud2019}, and measurement-free 
fault-tolerant architectures~\cite{Heussen2024,Veroni2025,Butt2026,PazSilva2010,Crow2016}. Coherent bit- 
and phase-flip recovery using inverse encoding and Toffoli correction has been demonstrated on superconducting 
hardware~\cite{Reed2012}, while optimized coherent recovery has also been investigated for neutral 
atoms~\cite{Veroni2024}. These developments raise a central implementation question: how do recovery mechanism 
and ordering jointly influence logical-state preservation and physical-resource requirements?

Here, we experimentally benchmark MB and MF recovery using three-qubit repetition and nine-qubit Shor codes 
on IBM superconducting processors~\cite{IBMQuantum}. Our objective is to determine how recovery 
mechanism and ordering jointly influence logical-state preservation and implementation resources. By combining 
ideal logical-channel validation, matched-input hardware comparisons, quantum-state tomography, no-recovery 
controls, and circuit-level fault analysis, we distinguish logical correctness, population agreement, 
full-state preservation, and fault tolerance.

Beyond conventional MB--MF comparisons, we investigate recovery ordering through conventional and decode-first
implementations of both mechanisms for the nine-qubit Shor code. Within the tested hardware ensemble,
the fidelity gains associated with recovery ordering exceed the corresponding MB--MF differences, while
decode-first recovery substantially reduces implementation resources. These findings identify
recovery ordering as a key design consideration for hardware-efficient terminal logical recovery, without
establishing architecture-independent superiority or repeated-cycle fault tolerance.

The remainder of this paper is organized as follows. Section~\ref{sec:three} compares measurement-based and
measurement-free recovery for three-qubit repetition codes in terms of population fidelity and
coherent-resource cost. Section~\ref{sec:nine} investigates the nine-qubit Shor code, presenting ideal 
logical-channel validation, conventional and decode-first implementations, hardware population and full-state
tomography benchmarks, no-recovery controls, and circuit-level fault analysis. Finally, Sec.~\ref{sec:summary}
summarizes our conclusions and discusses future outlook.

\section{Three-Qubit Measurement-based and Measurement-free Quantum Error Correction}
\label{sec:three}

\begin{figure*}[th]
\centering
\includegraphics[width=0.98\textwidth]{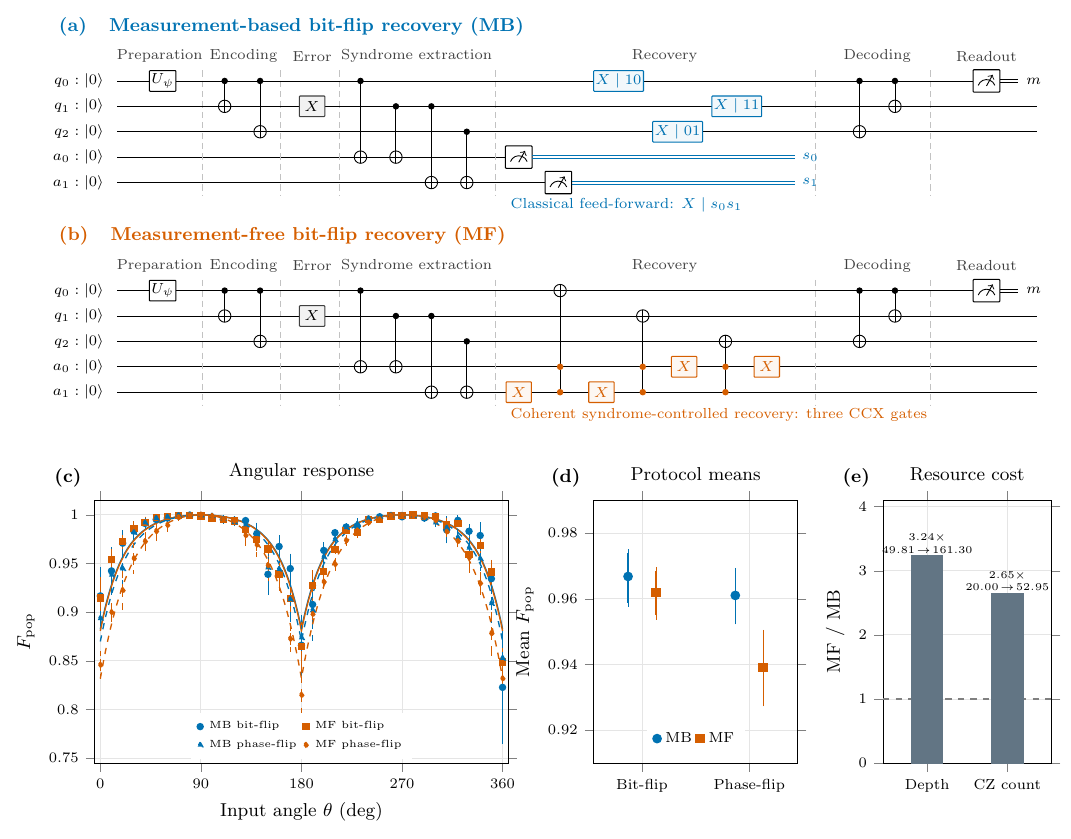}
\caption{
\textbf{Three-qubit recovery architectures, hardware performance, and coherent-resource tradeoff.}
(a) MB bit-flip recovery through ancilla-assisted syndrome measurements and classically conditioned corrections.
(b) MF bit-flip recovery through coherent syndrome extraction and three CCX gates, without intermediate measurement 
or classical feed-forward.  Both circuits illustrate archived logical implementations
with a representative injected $X$ error on $q_1$. (c) Angular population fidelities averaged over available
error locations (error bars: SEM), with effective logical-$X$ fits and markers at measured angles only.
(d) Mean population fidelities including $|\pm i\rangle$ preparations (95\% configuration-level stratified
percentile-bootstrap intervals).  (e) MF/MB resource ratios for matched bit-flip recovery:
depth, $49.81\rightarrow161.30$ ($3.24\times$); CZ count, $20.00\rightarrow52.95$ ($2.65\times$).}
\label{fig:3q}
\end{figure*}

The three-qubit bit-flip repetition code encodes a logical qubit as 
\begin{equation}
 |0_L\rangle = |000\rangle,\quad |1_L\rangle=|111\rangle.
\end{equation}
Phase-flip protection is obtained through Hadamard basis transformations, with the additional input 
Hadamard reversed during decoding.  Figures~\ref{fig:3q}(a) and \ref{fig:3q}(b) illustrate the MB and MF
bit-flip recovery circuits, respectively. Both extract syndromes associated with the parity operators
$Z_0Z_1$ and $Z_1Z_2$. MB recovery measures the ancillary qubits and applies classically conditioned 
corrections, whereas MF recovery retains the syndrome coherently and implements the corresponding 
correction through three CCX gates and single-qubit $X$ gates. Both subsequently decode the logical state.
Methodological background is given in Ref.~\cite{bhattarai2022design}. These repetition codes protect 
against their respective error classes, not arbitrary single-qubit Pauli errors.

Logical inputs are prepared as
\begin{equation}
 |\psi(\theta)\rangle=R_y(\theta)|0\rangle
 =\cos\frac{\theta}{2}|0\rangle+\sin\frac{\theta}{2}|1\rangle,
 \label{eq:ry}
\end{equation}
supplemented by $|\pm i\rangle=(|0\rangle\pm i|1\rangle)/\sqrt{2}$. All four protocols cover the full angular grid from $0^\circ$ to $360^\circ$ in $10^\circ$ increments.
Including complementary preparations and all three
error locations gives 117 configurations per protocol,
for a total of 468 configurations, with 4096 shots
per configuration. Detailed data verification and
provenance are provided in Sec.~S1 of the Supplemental
Material~\cite{SupplementalMaterial}.

Angular and complementary preparations are measured in the $Z$ and $Y$ bases, respectively.
The decoded population fidelity is the squared Bhattacharyya coefficient~\cite{Bhattacharyya1943}
\begin{equation}
 F_{\mathrm{pop}}(m,q)=
 \left(\sqrt{m_0q_0}+\sqrt{m_1q_1}\right)^2,
 \label{eq:fpop}
\end{equation}
where $m$ and $q$ denote normalized measured and ideal probabilities in the same measurement basis.
This metric quantifies population agreement but does not establish full-state preservation.
Three-qubit hardware tomography is unavailable.  Noiseless logical-channel tests of exported native
circuit sequences verify the intended recovery behavior across the independently audited subset
of hardware configurations.

Paired MB--MF confidence intervals are obtained from $100{,}000$ percentile-bootstrap resamples
(seed 2026), stratified by campaign and state category. These intervals characterize
configuration-level variability rather than reproducibility across independent hardware
realizations. Detailed verification and statistical procedures are provided in Sec.~S1 of 
the Supplemental Material~\cite{SupplementalMaterial}.

Figure~\ref{fig:3q}(d) compares the four recovery
protocols. Mean population fidelities are 0.9668 (MB)
and 0.9620 (MF) for bit-flip recovery, and 0.9610 (MB)
and 0.9391 (MF) for phase-flip recovery. The corresponding
MB--MF differences are 0.0048 and 0.0219, with paired
95\% configuration-level bootstrap confidence intervals
of $[0.0009,0.0088]$ and $[0.0155,0.0282]$.
Restricting the bit-flip comparison to angular inputs
reduces the difference to 0.0017, with an interval
spanning zero ($[-0.0023,0.0057]$). Thus, MB achieves
higher aggregate fidelity, whereas the angular bit-flip
difference is not statistically resolved.

Eliminating intermediate measurements increases the
coherent-resource requirements of the MF implementation:
mean transpiled depth rises from 49.81 to 161.30 and
mean CZ count from 20.00 to 52.95
[Fig.~\ref{fig:3q}(e)].
For the $48$-job historical bit-flip calibration subset, MB and MF operated on different backends, with mean
$T_1=(176.88,208.79)~\mu$s, $T_2=(167.61,187.72)~\mu$s, and CZ-multiplicity-weighted errors of
$(0.001964,0.001409)$, respectively.  Consequently, the observed fidelity differences cannot
be attributed solely to recovery architecture.  Detailed calibration coverage is reported in the supporting
material.  These resource metrics quantify circuit complexity rather than scheduled execution latency.

The angular dependence in Fig.~\ref{fig:3q}(c) is consistent with effective population-changing logical noise.
For a stochastic logical-$X$ channel $\mathcal{E}_X(\rho)=(1-e)\rho+eX\rho X$, the populations transform as
$m_0=(1-e)q_0+eq_1$ and $m_1=(1-e)q_1+eq_0$.  Substitution into Eq.~(3) yields the fitted response,
with parameters
$e=(0.1174,0.1192,0.1300,0.1681)$
for MB bit-flip, MF bit-flip, MB phase-flip, and
MF phase-flip, respectively. Relative to the
phenomenological model
$F(\theta)=p+(1-p)\sin^2\theta$,
the effective model improves the in-sample $R^2$
from $(0.384,0.526,0.588,0.667)$
to $(0.682,0.811,0.864,0.931)$. However, a depolarizing channel with $\lambda=2e$
produces identical computational-basis population predictions, preventing unique identification of the
underlying logical noise channel.

Balanced populations at $90^\circ$ and $270^\circ$ are invariant under symmetric population exchange,
explaining the reduced sensitivity of $F_{\mathrm{pop}}$ near these angles.
The larger MB--MF differences for complementary $Y$-basis preparations further expose the limitations
of population-only characterization.  These results motivate the coherence-sensitive investigation of 
nine-qubit Shor recovery.

\section{Nine-qubit measurement-based and measurement-free quantum error correction}
\label{sec:nine}

\subsection{Shor recovery and logical correctness}
The nine-qubit Shor code combines repetition encoding in complementary bases to form a $[[9,1,3]]$ code
capable of correcting arbitrary single-qubit errors~\cite{Shor1995,Gottesman1997,NielsenChuang2010,LidarBrun2013}.
Both conventional implementations perform inner bit-flip recovery, inner decoding, phase recovery on
the block leaders $q_0$, $q_3$, and $q_6$, and outer decoding. MB uses syndrome measurements, resets, and
classically conditioned corrections, whereas Exact MF uses coherent syndrome-controlled recovery with
17 circuit qubits and 12 exact controlled-controlled-$X$ (CCX) gates, without intermediate measurement or reset.

A predefined Exact-MF audit spanning 39 preparations, three Pauli errors, nine locations, and three measurement
bases yields $39\times3\times9\times3=3159$ checks, all satisfying the basis-resolved population-fidelity
criterion $F_{\mathrm{audit}}\geq0.9999$.  An extended audit includes identity, Pauli, and coherent
rotation errors about the $X$, $Y$, and $Z$ axes at $\delta\in\{15^\circ,30^\circ,60^\circ,90^\circ,180^\circ\}$,
yielding $39[1+3(9)+3(5)(9)]=6357$ configurations per implementation. Conventional Exact MF and reference
dynamic MB achieve unit full-state fidelity within numerical precision, while both decode-first
implementations satisfy the threshold of $0.9999$.

Independent execution of the archived conventional MB and Exact MF builders verifies $1053$ full-state and
syndrome checks and 3159 basis checks per architecture.  All syndrome checks pass, with minimum full-state and
population fidelities of $0.9999999999999973$ and $0.9999999999999969$, respectively. Normalized Choi-state
tests across all $27$ single-Pauli error--location combinations per architecture yield a minimum
entanglement fidelity of $F_e=0.9999999999999978$ for both implementations.

These complementary audits establish ideal logical-state and logical-channel preservation under the tested error
models, including arbitrary logical inputs for single-qubit Pauli errors, but not fault tolerance
against internal circuit faults~\cite{Gottesman1998,Aliferis2006}.
Detailed circuit specifications, syndrome conventions, and validation procedures are provided in Secs.~S3
and S4 of the Supplemental Material.

\subsection{Conventional MB and Exact MF implementations}
\label{subsec:shor_gate_implementation}
We present compact Qiskit implementations of the conventional MB and Exact MF Shor recovery circuits,
preserving the logical gate sequences of the archived tomography builders. Both implementations share input
preparation, Shor encoding, physical error injection, and terminal logical readout, but differ in syndrome
processing and recovery operations. The decode-first implementations are presented separately in
Sec.~\ref{subsec:decodefirst_recovery}.

\paragraph{Common encoder and inverse encoder.} Let $q=(q_0,\ldots,q_8)$ denote the nine data qubits, with $q_0$
carrying the input $|\psi\rangle=\alpha|0\rangle+\beta|1\rangle$. The remaining data qubits are initialized in 
$|0\rangle$.  The encoder first establishes the outer repetition across the three block leaders $q_0,q_3,q_6$, 
applies Hadamard gates to the leaders, and encodes each leader in an inner three-qubit repetition block.
The logical codewords are
\begin{equation}
\begin{aligned}
 |0_L\rangle &=\frac{(|000\rangle+|111\rangle)^{\otimes 3}}
     {2\sqrt{2}},\\
 |1_L\rangle &=\frac{(|000\rangle-|111\rangle)^{\otimes3}}{2\sqrt{2}}.
\end{aligned}
\label{eq:qec_listing_codewords}
\end{equation}
The inner and outer decoding routines in Listing~\ref{lst:qec_encoder_main}, applied in that order,
implement the inverse encoder. In the conventional architecture, phase recovery is inserted between these 
two decoding operations.

\begin{table}[t]
\begin{lstlisting}[style=qecmain,caption={Common nine-qubit Shor encoder and its two inverse-encoding stages.},
label={lst:qec_encoder_main}]
def encode(qc, q):
    qc.cx(q[0], q[3])
    qc.cx(q[0], q[6])
    qc.h([q[0], q[3], q[6]])
    for b in (0, 3, 6):
        qc.cx(q[b], q[b+1])
        qc.cx(q[b], q[b+2])

def inner_decode(qc, q):
    for b in (0, 3, 6):
        qc.cx(q[b], q[b+2])
        qc.cx(q[b], q[b+1])

def outer_decode(qc, q):
    qc.h([q[0], q[3], q[6]])
    qc.cx(q[0], q[6])
    qc.cx(q[0], q[3])
\end{lstlisting}
\end{table}

\paragraph{Conventional MB recovery.} For a repetition block $d=(q_a,q_b,q_c)$, the syndrome corresponds
to the eigenvalues of $Z_aZ_b$ and $Z_bZ_c$. On a computational-basis component $|x_ax_bx_c\rangle$, 
the extracted bits are $s_0=x_a\oplus x_b$ and $s_1=x_b\oplus x_c$. The data qubits are
not measured directly. With Qiskit's little-endian register convention, the integer syndrome $s=s_0+2s_1$ 
determines the correction
\begin{equation}
 C_0=I,\quad C_1=X_a,\quad C_3=X_b,\quad C_2=X_c.
 \label{eq:qec_listing_mbmap}
\end{equation}
Listing~\ref{lst:qec_mb_main} uses two ancillary qubits and a dedicated two-bit classical register $r$ 
per block. The ancillas are reset before extraction and after conditional correction. The ideal
measurement-and-recovery channel is
\begin{align}
\mathcal R(\rho)=\sum_s C_s\Pi_s\rho\Pi_s C_s^\dagger\,,
\end{align} 
where $\Pi_s$ projects onto the corresponding parity sector.

\begin{table}
\begin{lstlisting}[style=qecmain,caption={Conventional MB repetition-block recovery using two ancillas 
and a two-bit classical register.},label={lst:qec_mb_main}]
def mb_block(qc, d, a, r):
    qc.reset(a[0])
    qc.reset(a[1])
    qc.cx(d[0], a[0])
    qc.cx(d[1], a[0])
    qc.cx(d[1], a[1])
    qc.cx(d[2], a[1])
    qc.measure(a[0], r[0])
    qc.measure(a[1], r[1])
    with qc.if_test((r, 1)):
        qc.x(d[0])
    with qc.if_test((r, 3)):
        qc.x(d[1])
    with qc.if_test((r, 2)):
        qc.x(d[2])
    qc.reset(a[0])
    qc.reset(a[1])
\end{lstlisting}
\end{table}

\paragraph{Conventional Exact MF recovery.}
The coherent counterpart extracts the same adjacent parities but replaces classical feed-forward with 
syndrome-controlled unitary gates. Before the retained post-correction CX sequence, the syndrome-conditioned
correction (excluding extraction) is
\begin{equation}
 U_C=\sum_{s=0}^{3} C_s\otimes |s\rangle\langle s|.
 \label{eq:qec_listing_mfmap}
\end{equation}
Open controls are realized by conjugating the corresponding ancilla with $X$.
Listing~\ref{lst:qec_mf_main} retains the original four post-correction CX gates per block ($16$ in total) for
archival reproducibility. These gates repeat the parity extraction in reverse order. On the corrected repetition
subspace, both parities vanish, so the retained syndrome is not erased by this sequence. Their inclusion increases
the coherent gate count and the number of enumerated fault patterns relative to a minimal implementation.
Each block uses three exact CCX gates and two initially zero ancillas, with no intermediate measurement or reset.

\begin{table}
\begin{lstlisting}[style=qecmain,caption={Conventional Exact MF repetition-block recovery, including 
the archived post-correction CX sequence.},label={lst:qec_mf_main}]
def mf_block(qc, d, a):
    qc.cx(d[0], a[0])
    qc.cx(d[1], a[0])
    qc.cx(d[1], a[1])
    qc.cx(d[2], a[1])
    qc.x(a[1])
    qc.ccx(a[0], a[1], d[0])
    qc.x(a[1])
    qc.ccx(a[0], a[1], d[1])
    qc.x(a[0])
    qc.ccx(a[0], a[1], d[2])
    qc.x(a[0])
    # Archived post-correction CXs
    qc.cx(d[2], a[1])
    qc.cx(d[1], a[1])
    qc.cx(d[1], a[0])
    qc.cx(d[0], a[0])
\end{lstlisting}
\end{table}

Listing~\ref{lst:qec_conv_main} assembles the three inner bit-flip recovery blocks, inner decoding, and 
a fourth repetition recovery on the Hadamard-transformed leaders. A second Hadamard layer restores
the leader basis before outer decoding. The eight syndrome ancillas are allocated in four disjoint pairs. 
In MB, $r$ contains four two-bit classical registers; in Exact MF, $r$ is omitted.

\begin{table}
\begin{lstlisting}[style=qecmain,caption={Complete conventional recovery schedule following encoding and 
error injection.},label={lst:qec_conv_main}]
def conventional(qc, q, a, r=None):
    blocks = ((0, 1, 2), (3, 4, 5),
              (6, 7, 8), (0, 3, 6))
    for j, inds in enumerate(blocks):
        if j == 3:
            inner_decode(qc, q)
            qc.h([q[0], q[3], q[6]])
        d = [q[i] for i in inds]
        pair = a[2*j:2*j+2]
        if r is None:
            mf_block(qc, d, pair)
        else:
            mb_block(qc, d, pair, r[j])
    qc.h([q[0], q[3], q[6]])
    outer_decode(qc, q)
\end{lstlisting}
\end{table}

\paragraph{Common logical readout.} All four recovery implementations return the logical output on $q_0$. 
Basis-resolved measurements apply $H$ for $X$, $S^\dagger$ followed by $H$ for $Y$, and no rotation for $Z$ 
before computational-basis measurement. Listing~\ref{lst:qec_readout_main} provides the shared readout routine, 
where $o$ denotes a one-bit classical output register.

\begin{table}
\begin{lstlisting}[style=qecmain,caption={Logical basis analysis and final measurement.},label={lst:qec_readout_main}]
def readout(qc, q, o, basis):
    if basis == 'X':
        qc.h(q[0])
    elif basis == 'Y':
        qc.sdg(q[0])
        qc.h(q[0])
    elif basis != 'Z':
        raise ValueError('Invalid basis')
    qc.measure(q[0], o[0])
\end{lstlisting}
\end{table}

A complete circuit is constructed by preparing $|\psi\rangle$ on $q_0$, applying \texttt{encode},
injecting the specified physical error, invoking the selected recovery routine, and applying
\texttt{readout}. These listings describe logical gate sequences rather than complete experimental
programs or transpiled native hardware circuits.

\subsection{Experimental population and full-state fidelities}

\begin{figure*}[t]
\centering
\includegraphics[width=.98\textwidth]{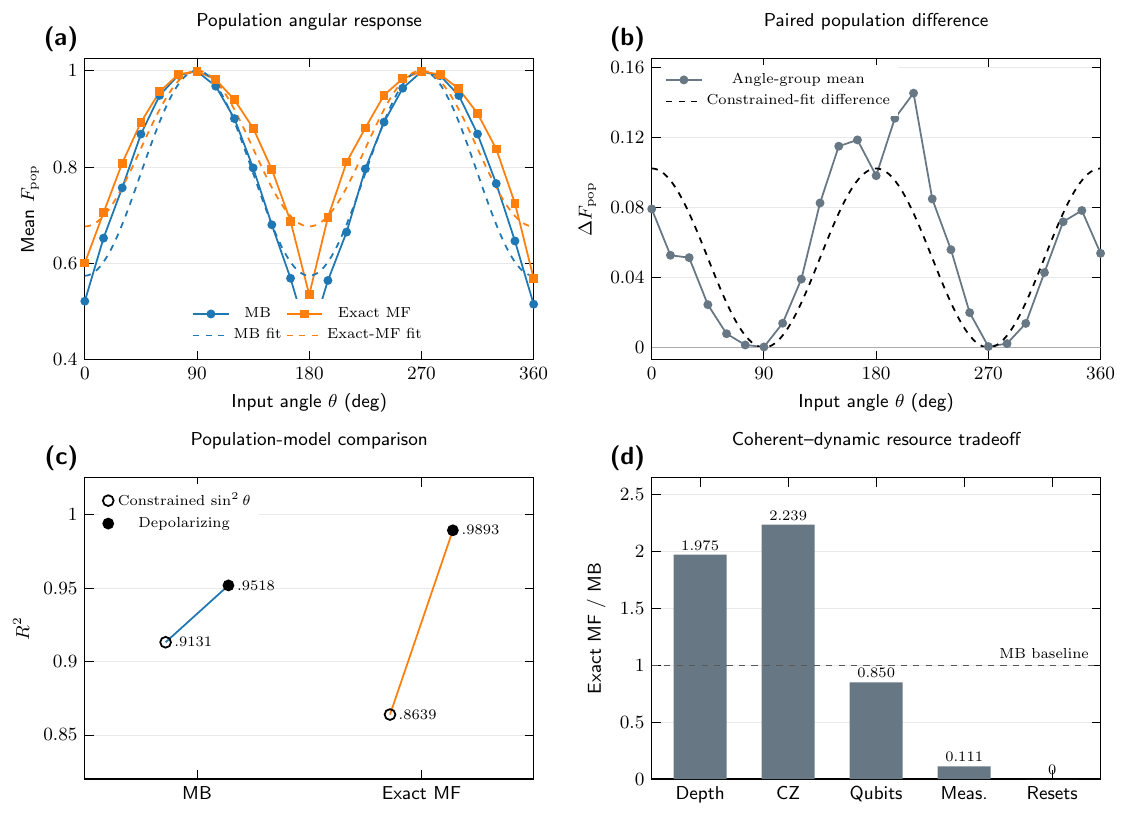}
\caption{\textbf{Nine-qubit population fidelity and resource tradeoff.}
(a) Angle-group mean $F_{\mathrm{pop}}$ across 25 matched inputs, each averaging 15 error--location configurations;
dashed curves show $F(\theta)=p+(1-p)\sin^2\theta$.  (b) Exact-MF minus MB angular mean differences and the
fit prediction $0.102232\cos^2\theta$.  (c) In-sample comparison of the constrained angular
response and effective depolarization.  (d) Exact-MF/MB resource ratios across all 405
configurations per implementation; the dashed line denotes equal resources.}
\label{fig:9qpop}
\end{figure*}

\begin{figure*}[t]
\centering
\includegraphics[width=.94\textwidth]{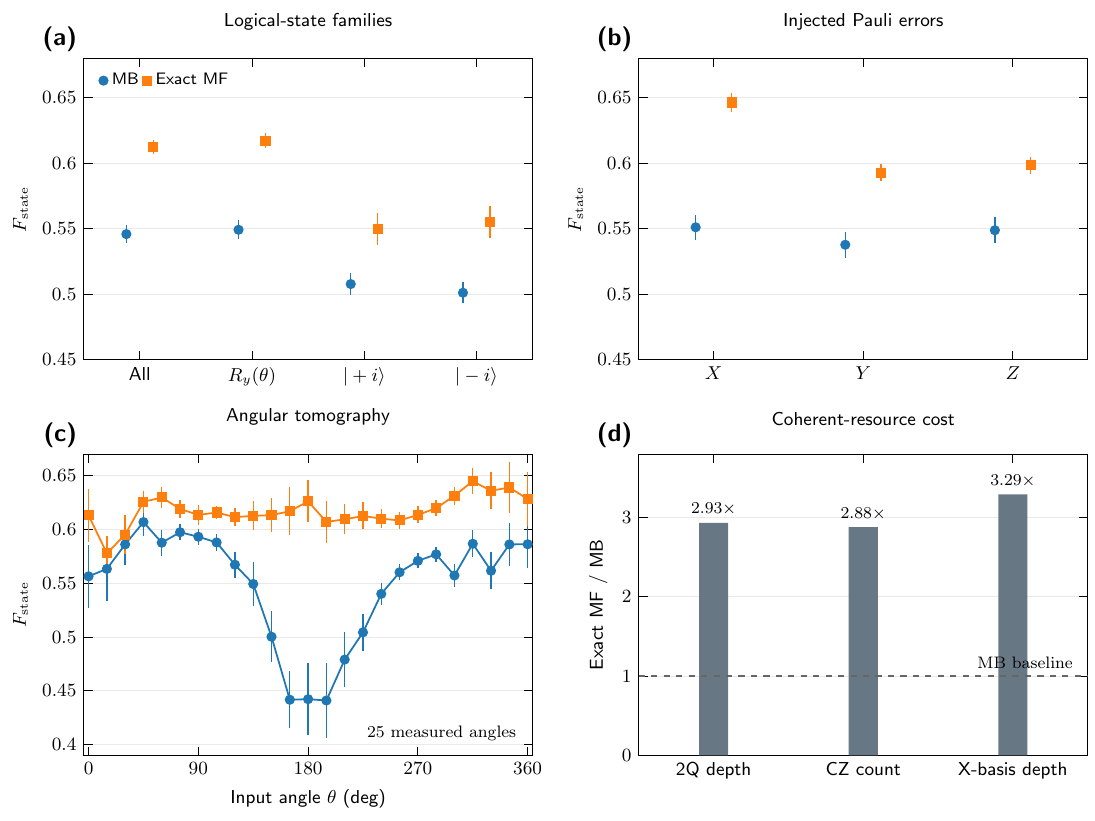}
\caption{\textbf{Nine-qubit full logical-state tomography and coherent-resource cost.}
(a) Mean $F_{\mathrm{state}}$ across all 405 logical configurations per protocol and the $R_y(\theta)$,
$|+i\rangle$, and $|-i\rangle$ state families.  (b) Pauli-resolved full-state fidelities.
(c) Angular tomography across 25 measured $R_y(\theta)$ inputs from $0^\circ$ to $360^\circ$ in $15^\circ$
increments, each averaging 15 error--location configurations.  Error bars in (a)--(c) denote configuration-level 
SEM.  (d) Coherent-resource ratios for Exact MF relative to MB.}
\label{fig:9qtomo}
\end{figure*}

The conventional MB and Exact MF population and tomography campaigns were conducted separately on
\texttt{ibm\_fez} using Qiskit Runtime with $4096$ shots per 
circuit~\cite{IBMRuntimeJobV2,McKay2018,JavadiAbhari2024,Alexander2020}. The population campaign comprises 
375 matched $R_y(\theta)$ configurations per implementation (25 angles, three Pauli errors, and five data-qubit
locations), supplemented by $30$ complementary-state configurations. The latter yield mean population
fidelities of $0.998033$ (MB) and $0.999840$ (Exact MF), reflecting balanced computational-basis populations
without necessarily establishing coherence preservation.

The archived population fidelities use the normalized rounded reference-count convention,
$q_0=\operatorname{round}[4096\cos^2(\theta/2)]/4096$ and $q_1=1-q_0$, with $q_0=q_1=1/2$ for
$|\pm i\rangle$. The primary population comparison focuses on angular inputs.

The population circuits use transpiler optimization levels $1$ (MB) and $3$ (Exact MF), whereas both
tomography implementations use level 3, with a common seed of $42$. These differences preclude
isolating recovery architecture from compilation effects. The matched mean population fidelities are
\begin{equation}
 \overline{F}_{\mathrm{MB}}=0.788113,\qquad
 \overline{F}_{\mathrm{MF}}=0.843474.
\end{equation}

Defining $\Delta F_i=F_{\mathrm{MF},i}-F_{\mathrm{MB},i}$ gives $\overline{\Delta F}=0.055361$, with a paired
95\% configuration-level percentile-bootstrap interval $[0.048939,0.061882]$ based on $100{,}000$ resamples
(seed 42)~\cite{EfronTibshirani1993}.  Exact MF achieves higher fidelity in $84.0\%$ of
matched configurations and a positive mean advantage across all tested error classes and locations.
These intervals characterize the sampled configuration ensemble without explicitly modeling shared calibration
or hardware-level correlations.

Historical active-qubit calibration means for (MB, Exact MF) in the population campaign are
$T_1=(120.57,126.37)~\mu\mathrm{s}$, $T_2=(66.80,74.48)~\mu\mathrm{s}$,
readout errors of $(0.0300,0.0137)$, and CZ-multiplicity-weighted errors of $(0.0486,0.0068)$,
respectively. Historical MB $T_2$ coverage is $95\%$, with missing values excluded without imputation.
These calibration differences introduce additional confounding factors in the hardware comparison.

The angular response in Fig.~\ref{fig:9qpop}(a) exhibits the near-equatorial maxima observed in the
three-qubit experiments. The phenomenological model
\begin{equation}
 F(\theta)=p+(1-p)\sin^2\theta
 \label{eq:phenomenological}
\end{equation}
gives $p=0.574384$ (MB) and $p=0.676616$ (Exact MF), with $R^2=0.913107$ and $0.863928$, respectively.
Here $p$ represents the fitted pole fidelity rather than a microscopic error probability.
The corresponding fitted separation, $\Delta F_{\mathrm{fit}}(\theta)=0.102232\cos^2\theta$,
is maximal at the poles and vanishes at the equator [Fig.~\ref{fig:9qpop}(b)].

As in Sec.~\ref{sec:three}, an effective depolarizing response $\mathcal{D}_\lambda(\rho)=(1-\lambda)\rho+
\lambda I/2$ provides a better in-sample description, with $R^2=0.9518$ (MB) and $0.9893$ (Exact MF)
[Fig.~\ref{fig:9qpop}(c)].  State-dependent fidelity under noisy channels has also
been examined in quantum teleportation~\cite{Oh2002}.  A residual logical-$Z$ error alone preserves
computational-basis populations, whereas the measured injected-$Z$ subset exhibits pronounced angular
modulation. The observed response therefore requires population-changing effects beyond residual logical-$Z$
errors alone, but does not uniquely identify the underlying physical noise mechanism.

To examine coherence beyond computational-basis populations, the independent tomography campaign
comprises $405$ matched logical configurations and 1215 basis-measurement circuits per protocol.
The $X$, $Y$, and $Z$ measurements share a common compiled physical circuit core and differ in the final
basis analysis. We reconstruct the decoded logical state using the linear Pauli 
estimator~\cite{James2001,Schwemmer2015}
\begin{equation}
 \rho_L^{\mathrm{lin}}
  = \frac{I+\langle X\rangle X+\langle Y\rangle Y+ \langle Z\rangle Z}{2},
 \label{eq:rho_lin}
\end{equation}
without positivity projection. The corresponding pure-target fidelity estimator is
\begin{equation}
 F_{\mathrm{state}}=
 \langle\psi_{\mathrm{id}}|\rho_L^{\mathrm{lin}}
 |\psi_{\mathrm{id}}\rangle.
 \label{eq:fstate}
\end{equation}
For $R_y(\theta)|0\rangle$, this reduces to $F_{\rm state} = [1+\sin\theta\langle X\rangle+
\cos\theta\langle Z\rangle]/2$, and for $|\pm i\rangle$ to $F_{\rm state} = (1\pm\langle Y\rangle)/2$.
Unlike computational-basis population fidelity, these expressions incorporate coherence through transverse
Bloch components. Although linear inversion does not enforce positivity, all 810 reconstructed states in 
this campaign satisfy $\|\mathbf r\|\leq1$ without positivity projection.

\begin{table}[t]
\caption{Nine-qubit population and tomography campaign means. Parentheses denote standard deviations (SDs) of
full-state fidelities across all configurations.  The campaigns are distinct hardware experiments.}
\label{tab:9qmeans}
\centering
\begin{ruledtabular}
\begin{tabular}{lcc}
Quantity & MB & Exact MF\\
\hline
Matched $R_y$ population (375)  &0.788113 &0.843474\\
All-state population (405)      &0.803662 &0.855056\\
Tomography $Z$ population       &0.823995 &0.872206\\
Tomography $F_{\mathrm{state}}$ &0.545947 &0.612502\\
(SD)&(0.076174)&(0.047859)\\
$R_y$ family&0.549263&0.617291\\
$|+i\rangle$ family&0.507812&0.549772\\
$|-i\rangle$ family&0.501172&0.555501\\
\end{tabular}
\end{ruledtabular}
\end{table}

The tomography results in Fig.~\ref{fig:9qtomo} and Table~\ref{tab:9qmeans} retain the performance
ordering observed in the population campaign.  Mean full-state fidelity increases from $0.545947$
(MB) to $0.612502$ (Exact MF), yielding a paired difference of 0.066555 with a 95\% percentile-bootstrap
interval $[0.058015,0.075184]$ from $100{,}000$ configuration-level resamples (seed 2026).
Exact MF achieves higher fidelity in $346$ of $405$ matched configurations and higher mean fidelity
across all tested Pauli classes, locations, and state families.

The mean angular advantage of $0.068028$ remains positive after excluding either the $360^\circ$
($0.069111$) or $0^\circ$ ($0.068499$) endpoint.  Leave-one-angle-out differences range from
$0.063199$ to $0.070484$, with Exact MF exceeding MB at all $25$ angle-group means. These tests establish
robustness to angle exclusion within the sampled ensemble, rather than reproducibility across
independent hardware realizations.

MB exhibits pronounced fidelity degradation near the south pole, whereas Exact MF shows weaker
angular dependence [Fig.~\ref{fig:9qtomo}(c)]. Finite-$T_1$ relaxation may contribute to MB
degradation near $|1\rangle$~\cite{Krantz2019}, although coherent errors, readout, mapping, and
calibration remain potential contributors. The separation between population and full-state
fidelities within the tomography campaign demonstrates the limitations of population-only 
characterization. Differences between the independent campaigns preclude attributing their fidelity 
separation solely to metric sensitivity.

The observed Exact-MF advantage occurs despite substantially greater coherent-resource requirements.
In the population campaign, mean transpiled depth increases from 192.78 to 380.78 and CZ count from
134 to 300, while physical-qubit count, measurements, and resets decrease from 20 to 17, nine to one,
and 16 to zero, respectively [Fig.~\ref{fig:9qpop}(d)].
The 20 physical qubits used by conventional MB reflect routing and transpilation overhead on
\texttt{ibm\_fez}, whereas the 17 qubits listed in Table~\ref{tab:qec_listing_resources} represent the
source-level allocation.  In the tomography campaign, mean two-qubit depth
increases from 46 to 135, CZ count from 107 to 308, and mean X-basis circuit depth from $118.741$ to
$390.948$ [Fig.~\ref{fig:9qtomo}(d)].

Historical tomography calibration means for (MB, Exact MF) are
$T_1=(146.39,141.10)\,{\mu\mathrm{s}}$, $T_2=(91.20,83.13)\,\mu\mathrm{s}$, and weighted CZ
errors of $(0.002185,0.001986)$.
However, the corresponding output-qubit $T_2$ values are $21.86\,\mu{\rm s}$ and $128.01\,\mu{\rm s}$, 
introducing an important confounder despite the shorter ensemble-averaged coherence times of Exact MF.
Local calibration errors do not directly determine end-to-end logical
fidelities~\cite{Magesan2012,Hashim2021,Winick2023,Cross2019,Jurcevic2021}.
The observed fidelity advantage therefore characterizes the realized hardware implementations rather than
establishing an architecture-only causal advantage of measurement-free recovery.

\subsection{Recovery controls and circuit fault sensitivity}
High decoded fidelity does not necessarily establish successful error correction. To distinguish active recovery
from state preservation under inverse encoding, we consider encoding, physical-error injection, and decoding without
recovery. For a Clifford Shor encoder $U_{\mathrm{enc}}$ and a single-qubit Pauli error $E_j$,
\begin{equation}
 U_{\mathrm{enc}}^\dagger E_j U_{\mathrm{enc}}
 \doteq P_L\otimes P_{\mathrm{aux}},
 \label{eq:residual_pauli}
\end{equation}
where $\doteq$ denotes equality up to global phase.  After tracing out the eight auxiliary qubits, the decoded
logical state is affected only by $P_L$.  Among the 27 single-Pauli error--location combinations,
the residual operators are 16 identities, five $X$, one $Y$, and five $Z$. The decoded fidelity therefore
depends on both the residual logical Pauli and the input state, rather than solely on the occurrence of a physical
error. Figure~\ref{fig:controls}(a,b) summarizes these controls; detailed derivations are provided in the
Supplemental Material~\cite{SupplementalMaterial}.

For example, an injected physical $X$ on $q_0$ becomes a residual logical $Z$ under inverse encoding.
For $|\psi\rangle=R_y(60^\circ)|0\rangle =(\sqrt{3}|0\rangle+|1\rangle)/2$, the decoded state is
$(\sqrt{3}|0\rangle-|1\rangle)/2$.  The computational-basis probabilities remain unchanged
despite reversal of the relative phase, yielding
\begin{equation}
 F_{\mathrm{pop},Z}=1,\qquad
 F_{\mathrm{state}}=
 \left|\frac34-\frac14\right|^2=\frac14.
 \label{eq:control_example}
\end{equation}
In contrast, an injected physical $X$ on $q_1$ produces $P_L=I$, preserving both fidelities.
Averaging over the 39 input preparations gives the no-recovery full-state fidelity
$[16(39)+5(18)+2+5(19)]/1053=0.770180$, compared with $1/3$ for the bare-qubit Pauli-error
control and unity for ideal active recovery.  The corresponding mean population fidelity is
$939/1053=0.891738$, reflecting both insensitivity to residual phase errors and redistribution of
physical errors into discarded auxiliary qubits.  These controls distinguish decoded-state preservation
from active correction and expose the limitations of population-only QEC benchmarking.

\begin{figure*}[t]
\centering
\includegraphics[width=.94\textwidth]{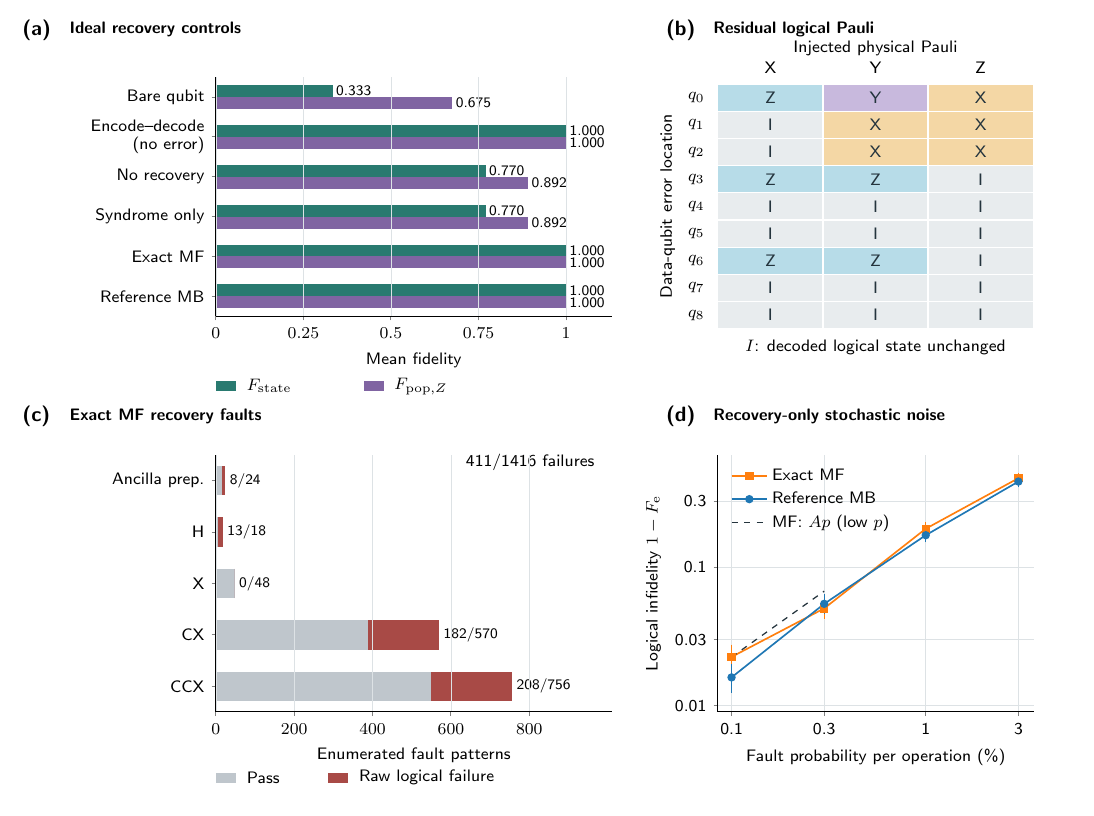}
\caption{\textbf{Ideal recovery controls and circuit-level fault sensitivity of nine-qubit Shor QEC.}
(a) Mean decoded full-state and computational-basis population fidelities across 1053 discrete Pauli-error
configuration labels per protocol.  The bare-qubit baseline is repeated across locations;
the error-free encoding--decoding control omits error injection.
(b) Residual logical Pauli operators after inverse encoding without active recovery; $I$ denotes
preservation of the decoded logical state.  (c) Single-fault enumeration for the original
12-CCX Exact-MF recovery, including syndrome-ancilla preparation. Of 1416 fault patterns, 411 satisfy the raw logical
failure criterion $F_e<1-10^{-9}$ without additional ideal recovery; these unweighted fractions are not
physical error probabilities.  (d) Recovery-only logical entanglement infidelity
under independent stochastic operation faults.  Error bars denote one Monte Carlo SEM from 2000
trajectories; the dashed line shows the leading-order Exact-MF response $Ap$, with $A=22.434921$.
All panels represent offline simulations.}
\label{fig:controls}
\end{figure*}

Ideal correction of pre-existing physical errors does not establish fault tolerance against internal circuit
faults. For the conventional 12-CCX Exact-MF circuit, we enumerate all $4^k-1$ nonidentity Pauli-product
faults after each modeled $k$-qubit operation, including ancilla preparation. Logical-channel preservation is
quantified through the entanglement fidelity of a maximally entangled input~\cite{Schumacher1996,Nielsen2002}.
A raw logical failure is defined by $F_e<1-10^{-9}$, without additional ideal recovery.
Of $1416$ enumerated fault patterns, 411 satisfy this failure criterion [Fig.~\ref{fig:controls}(c)].
These unweighted failure fractions characterize circuit sensitivity rather than physical error probabilities.

Under independent stochastic operation faults of probability $p$, the leading-order logical
entanglement infidelity obeys
\begin{equation}
 1-F_e(p)=Ap+O(p^2),
 \label{eq:fault_scaling}
\end{equation}
where $A$ is the sum of location-averaged single-fault infidelities. The recovery-only coefficients are
$17.133333$ (reference MB) and $22.434921$ (Exact MF), whereas the full modeled-circuit coefficients are
$30.666667$ and $32.234921$, respectively.  Independent Monte Carlo simulations with $2000$
trajectories per point (seed 2026) support this first-order behavior: at $p=0.001$, the recovery-only
infidelities are $0.0160$ (MB) and 0.0225 (Exact MF), increasing to $0.1710$ and $0.1905$ at $p=0.01$
[Fig.~\ref{fig:controls}(d)].

The nonzero first-order coefficients demonstrate sensitivity to individual internal faults under the
specified noise model. This does not contradict the distance-three capability of the Shor code, but
distinguishes correction of pre-existing errors from suppression of circuit-induced faults. The larger
Exact-MF coefficient indicates greater first-order sensitivity under this model, rather than predicting
the hardware fidelity ordering. The reference dynamic MB circuit is not assumed to be gate-level identical
to the hardware implementation, and neither hardware benchmark certifies repeated-cycle fault tolerance.
Detailed fault-enumeration and location-weighted simulation methods are provided in Sec.~S5 of the
Supplemental Material~\cite{SupplementalMaterial}.

\subsection{Decode-first logical recovery}
\label{subsec:decodefirst_recovery}

\paragraph{Mathematical formulation.} The coherent-resource requirements of conventional
recovery motivate an alternative ordering in which inverse encoding extracts the syndrome before
terminal logical correction. For a correctable Pauli error $E_j$, Eq.~\eqref{eq:residual_pauli}
implies
\begin{equation}
 U_{\mathrm{enc}}^\dagger E_j U_{\mathrm{enc}}
 |\psi\rangle|0\rangle^{\otimes8}
 =e^{i\gamma_j}P_j|\psi\rangle|s_j\rangle,
 \label{eq:decoded_syndrome}
\end{equation}
where $P_j$ is the residual logical Pauli operator and $s_j$ is the decoded syndrome. Correctable
errors sharing a syndrome require the same logical correction up to phase~\cite{KnillLaflamme1997}.
The ideal coherent terminal recovery is therefore
\begin{equation}
 U_{\mathrm{DF}}=
 \sum_s P_s^\dagger\otimes|s\rangle\langle s|,
 \label{eq:decodefirst}
\end{equation}
where $P_s$ denotes the residual logical Pauli associated with syndrome $s$, with unitary actions
assigned to unused syndrome sectors. Applying $U_{\mathrm{DF}}$ to Eq.~\eqref{eq:decoded_syndrome} yields
$e^{i\tilde\gamma_j}|\psi\rangle|s_j\rangle$. Tracing out the syndrome subsystem restores
$|\psi\rangle\langle\psi|$ independently of the logical input.

By linearity, this recovery also preserves the logical state under coherent combinations of errors within the
correctable operator span. Unlike recovery designed to maintain encoded protection for subsequent correction
cycles, this construction restores the unencoded logical output directly. The corresponding derivation
is provided in Sec.~S6 of the Supplemental Material.

\paragraph{Decode-first MB implementation.} For the encoder in Listing~\ref{lst:qec_encoder_main},
the eight decoded syndrome bits are indexed as $s_i$ on $q_{i+1}$, with $i=0,\ldots,7$.
The syndrome-dependent logical correction is determined by the Boolean expressions
\begin{equation}
\begin{aligned}
 c_X &= s_2s_5,\\
 c_Z &= s_0s_1\oplus s_3s_4\oplus s_6s_7.
\end{aligned}
\label{eq:qec_listing_dfbool}
\end{equation}
Products denote Boolean AND, and $\oplus$ denotes XOR. Applying $X^{c_X}$ followed by $Z^{c_Z}$
cancels $P_s$ up to a global phase.  Listing~\ref{lst:qec_dfmb_main} evaluates these
expressions from the eight measured syndrome bits in classical register $s$ and applies two
conditional branches. The eight nonlogical data wires serve as syndrome carriers, eliminating
the need for additional quantum ancillas.

\begin{table}
\begin{lstlisting}[style=qecmain,caption={Decode-first MB recovery with two Boolean conditional branches.},
label={lst:qec_dfmb_main}]
from qiskit.circuit.classical import expr

def df_mb(qc, q, s):
    inner_decode(qc, q)
    outer_decode(qc, q)
    for i in range(8):
        qc.measure(q[i+1], s[i])
    cx = expr.bit_and(s[2], s[5])
    u = expr.bit_and(s[0], s[1])
    v = expr.bit_and(s[3], s[4])
    w = expr.bit_and(s[6], s[7])
    cz = expr.bit_xor(
        expr.bit_xor(u, v), w)
    with qc.if_test(cx):
        qc.x(q[0])
    with qc.if_test(cz):
        qc.z(q[0])
\end{lstlisting}
\end{table}

\paragraph{Decode-first MF implementation.} The specialized coherent implementation realizes
terminal recovery by interleaving inverse-encoding and majority-correction gates, as specified in
Listing~\ref{lst:qec_dfmf_main}.  Three inner majority corrections precede the outer
Hadamard layer and one outer majority correction.  The combined recovery and decoding requires eight
CX, three $H$, and four exact CCX gates, without additional quantum ancillas, intermediate
measurements, or resets.

This construction realizes the same logical recovery channel on the correctable input subspace, rather
than necessarily implementing the full unitary $U_{\mathrm{DF}}U_{\mathrm{enc}}^\dagger$ on
arbitrary uncorrectable inputs. Alternative Toffoli decompositions may further reduce implementation
overhead, subject to logical and circuit-level validation~\cite{Maslov2016,Jones2013}.

\begin{table}
\begin{lstlisting}[style=qecmain,caption={Specialized exact four-CCX decode-first MF recovery.},
label={lst:qec_dfmf_main}]
def df_mf(qc, q):
    for b in (0, 3, 6):
        qc.cx(q[b], q[b+2])
        qc.cx(q[b], q[b+1])
        qc.ccx(q[b+1], q[b+2], q[b])

    qc.h([q[0], q[3], q[6]])
    qc.cx(q[0], q[3])
    qc.cx(q[0], q[6])
    qc.ccx(q[3], q[6], q[0])
\end{lstlisting}
\end{table}

\paragraph{Logical-resource comparison.} Table~\ref{tab:qec_listing_resources} compares
the logical recovery and decoding resources of the four Shor-code implementations. Relative to
conventional Exact MF, decode-first MF reduces the CCX count from 12 to 4 and the allocated
circuit-qubit count from 17 to 9, corresponding to reductions of 66.67\% and 47.06\%, respectively.
Decode-first MB similarly eliminates eight additional syndrome ancillas and 16 resets while
reducing the number of conditional branches from 12 to 2.

These source-level resource reductions are distinct from transpiled native-gate counts, routed physical
qubit requirements, and scheduled execution latency.

\begin{table}[t]
\caption{Logical resources for Shor recovery and decoding (MF denotes conventional Exact MF).
Counts exclude encoding, input preparation, error injection, and final basis analysis and readout.
Qubit counts refer to allocated circuit qubits, not routed hardware qubits. Conditional branches
count source-level classical conditions.}
\label{tab:qec_listing_resources}
\begin{ruledtabular}
\begin{tabular}{lrrrr}
 & MB & MF & DF-MB & DF-MF\\
\hline
Data qubits & 9 & 9 & 9 & 9\\
Syndrome ancillas & 8 & 8 & 0 & 0\\
Total qubits & 17 & 17 & 9 & 9\\
CCX & 0 & 12 & 0 & 4\\
Syndrome meas. & 8 & 0 & 8 & 0\\
Resets & 16 & 0 & 0 & 0\\
Cond. branches & 12 & 0 & 2 & 0\\
\end{tabular}
\end{ruledtabular}
\end{table}

All four implementations use the common logical readout in Listing~\ref{lst:qec_readout_main}.
The compact listings describe logical recovery constructions rather than verbatim experimental
programs. The hardware benchmark reuses archived native QPY circuits, preserving recovery instructions
while varying validated state-preparation and error-injection slots. The Supplemental 
Material~\cite{SupplementalMaterial}
documents the full implementations, execution metadata, and validation procedures.


\begin{figure*}[t]
\centering
\includegraphics[width=.94\textwidth]{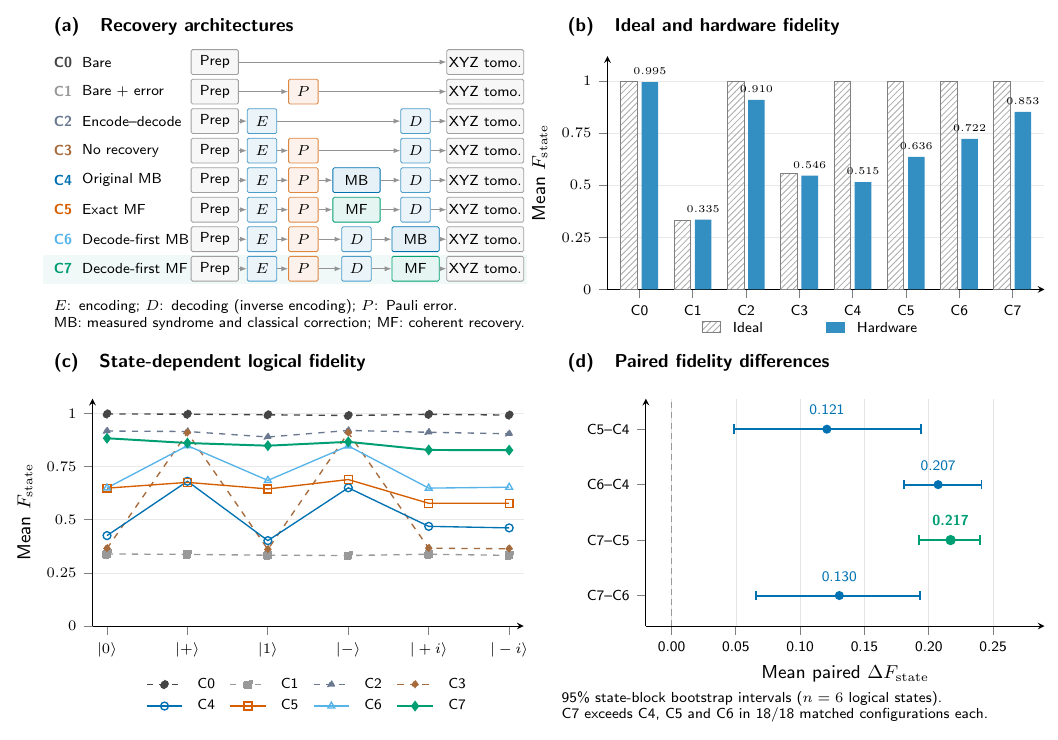}
\caption{\textbf{Eight-protocol benchmarking and decode-first recovery.}
(a) Functional sequences C0--C7: E, D, and P denote encoding, decoding (inverse encoding), and injected
Pauli error; MB and MF denote measurement-based and coherent syndrome-conditioned recovery.
The implemented coherent decoder interleaves inverse encoding and correction.
(b) Ideal and hardware mean full-state fidelities.  (c) State-resolved means; lines guide the eye.
(d) Paired mean differences with descriptive 95\% state-block bootstrap intervals ($n=6$ state blocks).
C7 exceeds each of C4, C5, and C6 in all 18 matched configurations.  Encoded error location $q_2$ is used on
\texttt{ibm\_marrakesh}; C1 instead uses bare-qubit error injection.}
\label{fig:decodefirst}
\end{figure*}

\paragraph{Hardware benchmarking.} To compare recovery orderings, we conducted an independent 
eight-protocol benchmark on \texttt{ibm\_marrakesh}
[Fig.~\ref{fig:decodefirst}(a)].  C0 and C1 are bare-qubit controls without and with
injected errors, respectively; C2 is error-free encoding--decoding, and C3 includes error injection
without recovery. C4 and C5 implement conventional MB and Exact MF, whereas C6 and C7 implement
decode-first MB and MF.

The benchmark uses six cardinal input states, with $X$, $Y$, and $Z$ errors injected at encoded
location $q_2$ for C3--C7. The 120 logical configurations require 360 tomography circuits,
each executed with 4096 shots across six jobs, one per input state. All protocols use physical
qubit 108 for final logical readout, controlling output-qubit selection but not the full physical
mapping or calibration conditions. This benchmark is distinct from the earlier five-location
population and tomography campaigns.

\begin{table}[t]
\caption{Eight-protocol benchmark: ideal and hardware mean full-state fidelities and mean hardware population
fidelity. Here, $n$ denotes the number of logical configurations per protocol.}
\label{tab:df_fidelity}
\centering
\begin{ruledtabular}
\begin{tabular}{lrrrr}
Protocol&$n$&$F_{\mathrm{id}}$
&$\overline F_{\mathrm{state}}$
&$\overline F_{\mathrm{pop}}$\\
\hline
C0&6&1&0.994954&0.998689\\
C1&18&1/3&0.335368&0.778694\\
C2&6&1&0.909993&0.967748\\
C3&18&5/9&0.545871&0.787502\\
C4&18&1&0.515123&0.804393\\
C5&18&1&0.635878&0.882232\\
C6&18&1&0.722399&0.889120\\
C7&18&1&0.852851&0.955111\\
\end{tabular}
\end{ruledtabular}
\end{table}

Table~\ref{tab:df_fidelity} and Fig.~\ref{fig:decodefirst} quantify the performance
of the eight protocols. The bare-error and no-recovery mean full-state fidelities of 0.335368
and 0.545871 closely agree with their ideal values $1/3$ and $5/9$, respectively.
Conventional MB (C4) and Exact MF (C5) achieve mean full-state fidelities of 0.515123 and 0.635878,
whereas decode-first MB (C6) and MF (C7) achieve 0.722399 and 0.852851.

C7 exceeds each of C4, C5, and C6 in all 18 matched state--error configurations. The C7--C5 mean
difference is $0.216973$, with a descriptive 95\% state-block bootstrap interval
$[0.192627,0.240017]$.

Relative to the no-recovery control C3, the bootstrap intervals include zero for both
conventional recoveries but remain positive for both decode-first implementations.
C7 achieves the largest absolute mean improvement, 0.306980, with an interval of
$[0.123332,0.489719]$.  Thus, the sampled ensemble supports improved state
preservation through decode-first recovery relative to both conventional recovery and no recovery.

For C3 at location $q_2$, the injected $X,Y,Z$ errors produce residual logical operators $I,X,X$,
respectively. The equal-weight logical channel is $\mathcal E_3(\rho)=\rho/3+2X\rho X/3$,
which preserves both $X$ eigenstates but gives fidelity $1/3$ for the four $Y$ and $Z$ eigenstates.
This predicts the ideal six-state mean of $5/9$ and explains why C3 can outperform active recovery
for selected inputs without correcting arbitrary logical states.

Paired percentile-bootstrap intervals are obtained from 10,000 resamples of the six logical-state
blocks (seed 42), retaining the paired error configurations within each block. Because input
state and hardware job are linked by design, these intervals characterize the sampled state ensemble
rather than reproducibility across independent calibration windows. Detailed statistical procedures
are provided in Sec.~S6 of the Supplemental Material~\cite{SupplementalMaterial}.

\begin{figure*}[t]
\centering
\includegraphics[width=.98\textwidth]{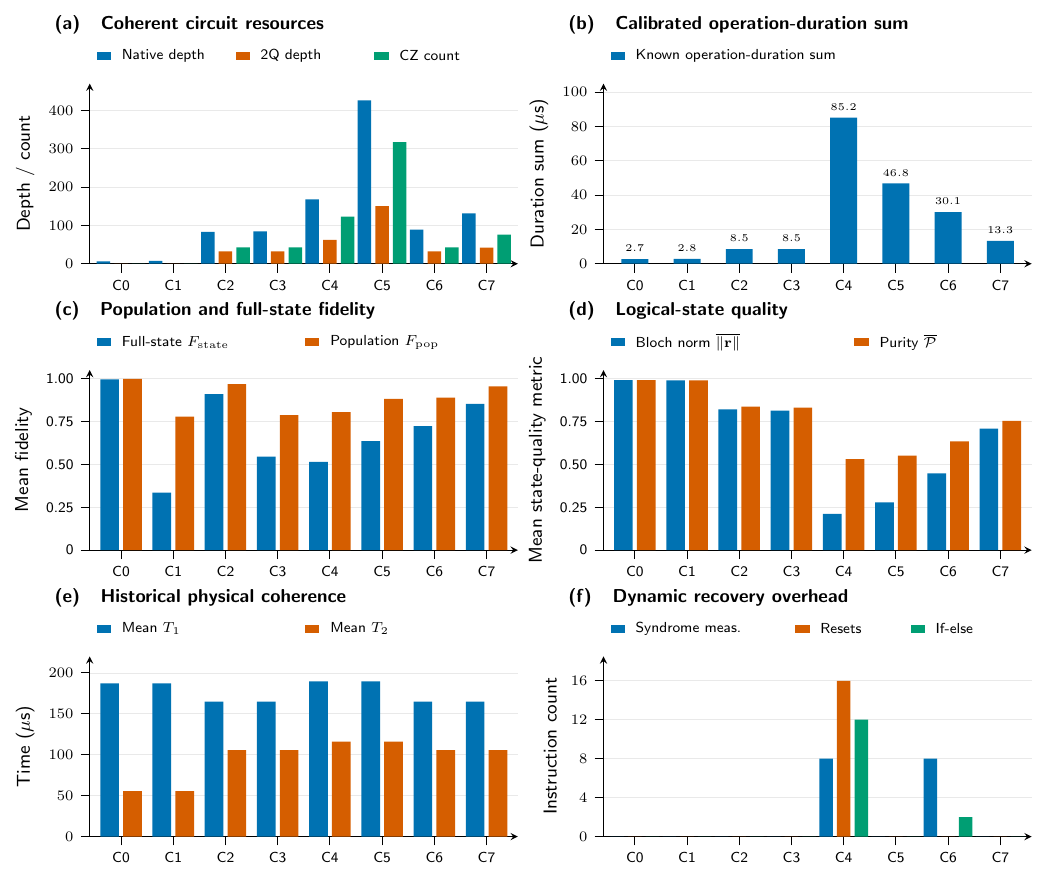}
\caption{\textbf{Hardware resources, historical calibration, and logical-state preservation.}
(a) Mean native depth, top-level two-qubit depth, and CZ count.
(b) Mean known calibrated operation-duration sum, not scheduled circuit runtime.
(c) Mean population and full-state fidelities.  (d) Mean reconstructed Bloch-vector length and purity.
(e) Historical physical-qubit $T_1$ and $T_2$, averaged over used qubits within circuits and then
over circuits.  (f) Structural counts of intermediate syndrome
measurements, resets, and classical conditional instructions, excluding final logical measurements.
All panels include C0--C7.  These quantities characterize implementation context
rather than independently identified causal noise mechanisms.}
\label{fig:hardware}
\end{figure*}

\begin{table}[t]
\caption{Mean native-resource metrics for the four active recoveries in the six-state benchmark.
$W_{\mathrm{cal}}$ is a calibrated operation-duration sum, not scheduled runtime.}
\label{tab:df_resources}
\centering
\begin{ruledtabular}
\begin{tabular}{lrrrr}
 & C4 MB & C5 MF & C6 DF-MB & C7 DF-MF\\
\hline
Depth&168.17&426.17&89.17&131.17\\
Two-qubit depth&62&150&32&42\\
CZ count&123&317&43&76\\
Physical qubits&17&17&12&12\\
Syndrome meas.&8&0&8&0\\
Resets&16&0&0&0\\
Conditional instr.&12&0&2&0\\
$W_{\mathrm{cal}}$ ($\mu$s)
&85.178&46.818&30.074&13.258\\
\end{tabular}
\end{ruledtabular}
\end{table}

\paragraph{Hardware resources and calibrated operation cost.} The fidelity improvement is accompanied by
substantial reductions in implementation resources [Table~\ref{tab:df_resources}].
Relative to conventional Exact MF, decode-first MF reduces CZ count from 317 to 76, native depth from
426.17 to 131.17, and two-qubit depth from 150 to 42, corresponding to reductions of 76.03\%,
69.22\%, and 72.00\%, respectively.  The physical-qubit footprint decreases from
17 to 12, compared with the source-level reduction from 17 to 9 in Table~\ref{tab:qec_listing_resources}.

Compared with decode-first MB, C7 requires 33 additional CZ gates but eliminates eight
intermediate syndrome measurements and two conditional instructions. Thus, decode-first
recovery reduces implementation resources for both mechanisms, while the coherent--dynamic
resource tradeoff remains [Figs.~\ref{fig:hardware}(a,f)]. The complete C0--C7 resource table is provided
in the Supplemental Material~\cite{SupplementalMaterial}.

Historical operation durations are approximately 68--69~ns for CZ, 2684~ns for measurement, and
2720~ns for reset. To characterize structural operation cost, we use the known calibrated
operation-duration sum
\begin{equation}
 W_{\mathrm{cal}}(c)=
 \sum_{j\in G_c^{\mathrm{known}}}t_j^{\mathrm{cal}},
 \label{eq:duration_sum}
\end{equation}
where $G_c^{\mathrm{known}}$ includes operation occurrences with known calibrated durations,
including conditional-branch contents but excluding control-flow nodes.

Intermediate measurements and resets in C4 alone contribute 64.992~$\mu$s to this sum.
For C5 and C7, the mean values are 46.818 and 13.258~$\mu$s, respectively, corresponding to
a reduction of 71.68\% [Fig.~\ref{fig:hardware}(b)]. Because parallel operations are counted separately,
conditional branches need not execute in every shot, and classical feedback latency is unresolved,
these sums quantify structural operation cost rather than scheduled runtime or protocol-specific
billing.


\paragraph{Logical-state preservation and coherence.} The tomography results further distinguish
state mixing from directional errors. Writing $\rho_L=(I+\mathbf r\cdot\boldsymbol\sigma)/2$,
the purity and pure-target fidelity are 
\begin{equation}
 \mathcal P=\frac{1+\|\mathbf r\|^2}{2},\qquad
 F_{\mathrm{state}}=
 \frac{1+\mathbf r_t\cdot\mathbf r}{2},
 \label{eq:purity}
\end{equation}
where $\mathbf r_t$ is the ideal unit Bloch vector.

The bare-error control C1 retains a mean purity of 0.990100 despite low target fidelity, consistent
with nearly pure but incorrectly oriented states.  For conventional MB and Exact MF, the mean
Bloch-vector lengths are 0.212088 and 0.278265, with mean purities of 0.529951 and 0.550848,
respectively.  For C7, these increase to $0.708365$ and $0.754202$ [Figs.~\ref{fig:hardware}(c,d)].

The higher terminal fidelity is therefore accompanied by reduced reconstructed state mixing.
All 120 linear reconstructions are positive semidefinite without positivity projection.
These quantities characterize complementary aspects of logical-state preservation but do
not uniquely identify a microscopic decoherence mechanism.

The mean physical coherence times for C4 and C5 are $T_1=189.68~\mu$s and $T_2=116.06~\mu$s,
compared with $T_1=164.69~\mu$s and $T_2=105.69~\mu$s for C6 and C7
[Fig.~\ref{fig:hardware}(e)].  The higher C7 fidelity is therefore not accompanied
by longer ensemble-averaged coherence times.  These physical-qubit calibration averages represent
neither logical lifetimes nor qubit-specific exposure times.


\paragraph{Recovery ordering versus recovery mechanism.} The four active recoveries enable a descriptive
two-factor comparison of recovery ordering and mechanism. Changing from conventional to decode-first
recovery increases mean full-state fidelity by $0.207275$ for MB and $0.216973$ for MF, whereas the
corresponding MF--MB differences are $0.120755$ and $0.130452$ for conventional and decode-first recovery,
respectively. Thus, within the tested hardware ensemble, both recovery-ordering gains exceed
either MB--MF difference.

Together with the substantial resource reductions, these results identify recovery ordering as a key
design consideration for hardware-efficient terminal logical recovery. The observed contrasts characterize
the realized implementations rather than independently isolated causal effects. Mapping, compilation,
local gate errors, and dynamic-control differences remain potential contributors. Broader conclusions
require all-location tests and independently repeated hardware experiments.

\section{Summary and Conclusion}
\label{sec:summary}
Our experiments characterize the tradeoff between coherent-circuit resources and dynamic-control operations
rather than establishing a universal performance ordering for MB and MF QEC. For three-qubit repetition codes,
MB achieves higher aggregate population fidelity, whereas the angular bit-flip fidelity difference is not
statistically resolved. For the nine-qubit Shor code, conventional Exact MF achieves higher mean population
and full-state fidelities despite greater coherent-resource requirements. Differences in mapping, compilation,
calibration, and dynamic control preclude an architecture-only causal interpretation.

In the independent six-state, single-error-location benchmark, decode-first MF increases mean full-state
fidelity from 0.6359 to 0.8529 relative to conventional Exact MF while reducing CZ count by 76.03\% and
transpiled circuit depth by 69.22\%. For both recovery mechanisms, the observed fidelity gains associated
with recovery ordering exceed the corresponding MB--MF differences.

Ideal logical-channel validation, no-recovery controls, and circuit-level fault analysis distinguish logical
correctness, population agreement, full-state preservation, and fault tolerance. Together, these findings identify
recovery ordering as a key design consideration for hardware-efficient terminal logical recovery.
All-location hardware tests, repeated experiments under matched calibration conditions, logical-process
characterization, and repeated correction cycles remain necessary to assess broader hardware performance and
fault-tolerant recovery.

\begin{acknowledgments}
This work used IBM Quantum services~\cite{IBMQuantum}. The views expressed here are the
authors' own and do not represent those of IBM.
\end{acknowledgments}

\section*{Data Availability}
The experimental data, submitted quantum circuits, historical calibration metadata, simulation results,
and analysis and verification codes supporting this study are available from the corresponding authors
upon reasonable request.

\section*{Author contributions}
P.B. developed the simulation and experimental QEC workflows, performed hardware experiments and data analysis, 
generated the figures, and drafted the manuscript. S.O. supervised the research and contributed to scientific 
interpretation and manuscript revision.

\bibliographystyle{apsrev4-2}
\bibliography{references}
\end{document}


\title{Supplemental Material: Benchmarking Measurement-Based and Measurement-Free Quantum Error Correction: 
Logical Correctness, Hardware Performance, and Fault Sensitivity}
\author{Pradip Bhattarai}
\email[Co-corresponding author: ]{pradip.bhattarai@siu.edu}

\author{Sangchul Oh}
\email[Co-corresponding author: ]{sangchul.oh@siu.edu}

\affiliation{School of Physics and Applied Physics, Southern Illinois University Carbondale,
Carbondale, Illinois 62901, USA}
\maketitle
This Supplemental Material provides the experimental methods, circuit specifications, logical validation,
statistical analyses, fault simulations, historical calibration data, and reproducibility documentation
underlying the main manuscript. It supplements the reported results for three-qubit repetition and
nine-qubit Shor codes, including conventional and decode-first MB and Exact MF recovery.

\section{Experimental datasets and verification}
The three-qubit hardware benchmark comprises 468
configurations, with 117 configurations per protocol.
All four protocols cover the full $R_y$ angular grid
from $0^\circ$ to $360^\circ$ in $10^\circ$ increments,
supplemented by the $|\pm i\rangle$ preparations and
three error locations, with 4096 shots per configuration.
Angular and complementary preparations are measured
in the $Z$ and $Y$ bases, respectively. Three-qubit hardware tomography is unavailable.
Paired MB--MF confidence intervals are obtained from 100,000 percentile-bootstrap resamples
(seed 2026), stratified by campaign and state category~\cite{EfronTibshirani1993}.
These intervals characterize configuration-level variability rather than uncertainty across
independent hardware realizations.

Experimental measurement counts, population fidelities,
and circuit resources for the 468 configurations were
cross-checked against archived IBM job records and
recovery documentation. Each configuration is represented
by a single hardware execution in the primary dataset.
For one MF phase-flip configuration ($q_2$, $\theta=320^\circ$), the historical text
record contains counts $(3144,952)$, whereas the archived numerical array and repeated IBM retrieval
give $(3042,1054)$.  The latter counts are retained in the primary
dataset. Using the alternative counts or excluding the matched pair yields phase-flip MB--MF mean
differences of 0.021862 and 0.021962, respectively, compared with 0.021944 in the primary dataset.
The observed performance ordering is therefore robust to this record discrepancy.

Independent noiseless simulations of exported native
circuit sequences confirm the intended logical-state
and logical-channel behavior across the audited subset
of hardware configurations. Routing-aware verification establishes individual
stage equivalence for 345 circuits.  The remaining 63 unmarked MB circuits pass
logical-channel and expected-syndrome tests, although their individual stages cannot be uniquely
isolated.  These tests establish ideal logical correctness rather than circuit-level fault tolerance.  
The audit uses exported native sequences with original QPY integrity checks, rather than
independently regenerating every exported sequence from the QPY binaries.

The conventional nine-qubit population and tomography campaigns use \texttt{ibm\_fez}, whereas the
decode-first campaign uses \texttt{ibm\_marrakesh}.  The archived software environment comprises
Qiskit 2.4.1, Qiskit Aer 0.17.2, and qiskit-ibm-runtime 0.46.1%
~\cite{McKay2018,JavadiAbhari2024,Alexander2020,IBMRuntimeJobV2}.
The population workflows use SABRE layout and routing with seed 42 and optimization levels 1 and 3 for
MB and Exact MF, respectively.  Both conventional tomography workflows use
optimization level 3 and seed 42, as documented in their master datasets.
Archived Runtime options contain no explicitly specified dynamical-decoupling, twirling, resilience,
or error-mitigation settings; service defaults cannot be excluded.
The conventional MB dynamic circuit contains eight syndrome measurements, 16 resets, and 12 conditional
branches.  Resource metrics refer to the submitted transpiled circuits.
The primary nine-qubit population comparison contains $25\times3\times5=375$ matched angular configurations
per implementation, supplemented by $2\times3\times5=30$ complementary-state configurations.
The archived population fidelities are consistent with the normalized rounded reference-count
convention,
$q_0=\operatorname{round}[4096\cos^2(\theta/2)]/4096$,
$q_1=1-q_0$, and $q_0=q_1=1/2$ for $|\pm i\rangle$.
The original fidelity values are retained.
Ties are defined by
$|F_{\mathrm{MF},i}-F_{\mathrm{MB},i}|
\leq10^{-8}+10^{-5}|F_{\mathrm{MB},i}|$.
Paired percentile-bootstrap intervals use 100,000 resamples (seed 42).
Resource means include all 405 configurations per protocol.

The independent conventional tomography campaign contains 405 matched logical configurations and
1215 basis-measurement circuits per protocol.  The three measurement bases share a common
compiled physical circuit core.  The linear Pauli estimator imposes no positivity
constraint~\cite{James2001,Schwemmer2015}.  Nevertheless, all 810 reconstructed logical states
are positive semidefinite without positivity projection.  Paired percentile-bootstrap intervals use 100,000
resamples (seed 2026).  Neither the population nor tomography bootstrap
explicitly models shared hardware calibration or hardware-level correlations.
An interval containing zero does not establish statistical equivalence.
The physically equivalent $0^\circ$ and $360^\circ$ preparation labels are retained as distinct
measured configurations in the primary datasets.

\section{Angular models and resolved hardware results}

\begin{table}[t]
\caption{Three-qubit hardware sample sizes, mean population fidelities, sample standard deviations
(SDs), standard errors of the mean (SEMs), and mean native circuit resources.
The fidelity metric is basis matched: $Z$ for angular inputs and $Y$ for complementary inputs.}
\centering
\small
\begin{ruledtabular}
\begin{tabular}{lrrrrrr}
Protocol & $N$ & Mean $F_{\rm pop}$
& SD & SEM & Depth & CZ\\
\hline
MB bit-flip   &117&0.966801&0.049870&0.004610&49.81 &20.00\\
MF bit-flip   &117&0.961955&0.054305&0.005021&161.30&52.95\\
MB phase-flip &117&0.961031&0.050396&0.004659&55.92 &19.93\\
MF phase-flip &117&0.939087&0.089335&0.008259&170.43&51.85\\
\end{tabular}
\end{ruledtabular}
\end{table}

For the ideal $R_y(\theta)|0\rangle$ input with $0\le\theta\le\pi$, $q_0=\cos^2(\theta/2)$ and 
$q_1=1-q_0$.  A logical-$X$ channel with error parameter $e$ gives 
$m_0=[1+(1-2e)\cos\theta]/2\equiv\cos^2(\theta_e/2)$, which defines a shifted polar angle 
$\theta_e\in[0,\pi]$ through $\cos\theta_e=(1-2e)\cos\theta$.
The squared population fidelity $F_{\mathrm{pop}}=\bigl(\sum_i\sqrt{q_i m_i}\bigr)^2$ then 
becomes
\begin{equation}
F_{\mathrm{pop}}(\theta;e)
 =\left[ \cos\left( \frac{\theta}{2} \right) \cos\left( \frac{\theta_e}{2}\right) 
 + \sin\left( \frac{\theta}{2} \right) \sin\left( \frac{\theta_e}{2}\right)\right]^2
 = \cos^2\!\left(\frac{\theta_e-\theta}{2}\right).
\end{equation}
Thus $F_{\mathrm{pop}}=1-e$ at the poles ($\theta=0,\pi$), whereas
$F_{\mathrm{pop}}=1$ at the equator ($\theta=\pi/2$) for any $e$.
The depolarizing model $\mathcal D_\lambda(\rho)=(1-\lambda)\rho+\lambda I/2$ gives identical 
$Z$-basis populations when $\lambda=2e$.  For pure angular inputs, however, the full-state predictions
differ: $F_X=1-e\cos^2\theta$ and $F_{\mathrm{dep}}=1-\lambda/2$. Identical population responses 
therefore do not uniquely identify the underlying logical channel.

Three-qubit fits use unweighted least squares over individual angular configurations (111 angular observations per protocol), excluding complementary states. Nine-qubit 
population fits instead use 25 equally weighted angle-group means, each averaging $15$ configurations.
The depolarizing model improves the MB in-sample fit, increasing $R^2$ from 0.9131 to 0.9518 and reducing
RMSE from $0.05121$ to $0.03815$.  The fitted $\lambda$ reaches the imposed boundary
near 1.  For Exact MF, $R^2$ increases from 0.8639 to 0.9893, RMSE decreases from $0.05225$ 
to $0.01463$, and $\lambda=0.844084$. The injected-$Z$ subset fits are $0.579217+0.420783\sin^2\theta$
(MB, $R^2=0.909236$) and $0.645160+0.354840\sin^2\theta$ (Exact MF, $R^2=0.880743$).
A purely residual logical-$Z$ channel leaves ideal computational-basis populations unchanged.
The observed angular modulation therefore cannot be explained by residual logical-$Z$ errors alone.

The original 18-angle diagnostic analysis is retained for historical comparison rather than as 
a primary result. All 25 angle blocks are available in the archived master data and are displayed 
in Fig.~3(c) of the main text. We fit the 25 angle-group means, without weights, to
$F(\theta)=A+B\sin^2\theta$.  For MB, the fit gives $A=0.516$ and $B=0.068$ with $R^2=0.242$ and an
RMSE of $0.043$, so $\sin^2\theta$ accounts for only about a quarter of
the angular variance.  For Exact MF, $A=0.617$ and $B=0.002$ with $R^2=0.002$ and an RMSE of
$0.014$, which is indistinguishable from the constant mean $0.617$.
The constant mean for MB is $0.549$.  Imposing unit fidelity at the equator, $A+B=1$, gives $R^2=-22.2$ for MB
and $-251$ for Exact MF. The constrained model therefore describes the data far worse than a
constant, and neither data set shows the recovery to $F=1$ at
$\theta=\pi/2$ expected for a pure logical-$X$ channel.
The earlier 18-angle results come from an incomplete grid and should not be read as full-grid 
fits.  Fitting them to $A+B\sin^2\theta$ gives $A=0.481$, $B=0.109$, $R^2=0.499$, and 
an RMSE of $0.039$ for MB, and $A=0.607$, $B=0.009$, $R^2=0.085$, and an RMSE of $0.011$ 
for Exact MF.  The corresponding constant means are $0.539$ and $0.612$. Imposing unit 
fidelity at the equator, $A+B=1$, gives $R^2=-19.6$ for MB and $-410$ for Exact MF, 
again far worse than a constant.

\begin{table}[t]
\caption{Matched nine-qubit population and tomography means by injected Pauli. Each class contains 125
population and 135 tomography configurations per protocol.}
\centering
\small
\begin{ruledtabular}
\begin{tabular}{lrrrr}
&\multicolumn{2}{c}{Population}
&\multicolumn{2}{c}{Full-state}\\
Error&MB&Exact MF&MB&Exact MF\\
\hline
$X$&.783020&.864861&.551135&.646443\\
$Y$&.790511&.837538&.537815&.592684\\
$Z$&.790807&.828022&.548891&.598378\\
\end{tabular}
\end{ruledtabular}
\end{table}

\begin{table}[!htbp]
\caption{Nine-qubit matched means by data-qubit
error location.}
\centering
\small
\begin{ruledtabular}
\begin{tabular}{lrrrr}
&\multicolumn{2}{c}{Population}
&\multicolumn{2}{c}{Full-state}\\
Location&MB&Exact MF&MB&Exact MF\\
\hline
$q_0$&.781356&.863663&.520690&.617837\\
$q_1$&.780047&.808886&.525607&.626769\\
$q_4$&.811543&.847316&.536581&.613119\\
$q_7$&.777753&.833223&.568523&.598276\\
$q_8$&.789864&.864281&.578333&.606508\\
\end{tabular}
\end{ruledtabular}
\end{table}

Over all tomography configurations, the standard deviation is $0.076$ for MB and $0.048$ 
for Exact MF, with standard errors of the mean (SEMs) of $0.0038$ and $0.0024$.
The nominal 95\% $t$ intervals are $[0.539,0.553]$ and $[0.608,0.617]$. These intervals 
describe variation among configurations, not among independent hardware repetitions.
For injected $(X,Y,Z)$ errors, the SEMs are $(0.0062,0.0066,0.0068)$ for MB and 
$(0.0039,0.0034,0.0034)$ for Exact MF.

\subsection{Complete angular tomography and sensitivity to sampling}
For each preparation label $\theta$, the three Pauli errors and five encoded locations define a block of
$N=15$ matched configurations.  From the recorded counts, $r_B=(n_{B,0}-n_{B,1})/(n_{B,0}+n_{B,1})$
for $B=X,Y,Z$.  For a pure target with Bloch vector $\mathbf r_t$,
the reconstructed fidelity is 
\begin{align}
F_{\mathrm{state},i}=(1+\mathbf r_t\cdot\mathbf r_i)/2\,.
\end{align}
For each block, we report $\overline F=N^{-1}\sum_i F_i$ and
$\mathrm{SEM}=s/\sqrt{N}$, where $s^2=(N-1)^{-1}\sum_i(F_i-\overline F)^2$.
Each measurement basis uses 4096 shots.  Table~\ref{tab:angles} reproduces the complete dataset
plotted in main-text Fig.~3(c).  The seven previously unplotted angles are obtained
from the archived measurements, without interpolation or additional QPU measurements.
The complete angular mean difference is 0.068028.  Excluding $360^\circ$ yields 0.069111, whereas
excluding $0^\circ$ yields 0.068499.  Across all 25 single-angle omissions, the mean
difference remains within $[0.063199,0.070484]$.  All 25 angle-group means favor Exact MF.
This range represents a descriptive sensitivity analysis rather than a confidence interval and does
not imply that every individual configuration favors MF.
The primary full-state mean difference of 0.066555 over 405 matched pairs additionally includes 30
complementary-state configurations.  These results establish robustness to individual-angle
exclusion within the measured ensemble, rather than reproducibility across independent calibration windows.

\begin{table}[t]
\caption{Full 25-angle tomography: means and configuration-level SEM (15 configurations per
angle and protocol); $\Delta$ denotes Exact MF minus MB.}
\label{tab:angles}
\centering
\small
\begin{ruledtabular}
\begin{tabular}{rrrrrr}
$\theta$ (deg)& MB mean & MB SEM & MF mean & MF SEM & $\Delta$\\
\hline
0 & 0.556494 & 0.025401 & 0.613200 & 0.020621 & 0.056706 \\
15 & 0.563411 & 0.025947 & 0.577872 & 0.012237 & 0.014461 \\
30 & 0.586196 & 0.015227 & 0.595269 & 0.014300 & 0.009073 \\
45 & 0.606918 & 0.009184 & 0.625735 & 0.006598 & 0.018817 \\
60 & 0.587744 & 0.008327 & 0.629811 & 0.005748 & 0.042068 \\
75 & 0.597485 & 0.003807 & 0.619156 & 0.004286 & 0.021672 \\
90 & 0.593294 & 0.003703 & 0.613525 & 0.005098 & 0.020231 \\
105 & 0.588006 & 0.004068 & 0.615850 & 0.002302 & 0.027844 \\
120 & 0.567261 & 0.008431 & 0.611507 & 0.004827 & 0.044246 \\
135 & 0.549396 & 0.016882 & 0.612718 & 0.009755 & 0.063322 \\
150 & 0.500310 & 0.019666 & 0.613380 & 0.011880 & 0.113069 \\
165 & 0.441759 & 0.022397 & 0.617005 & 0.018226 & 0.175246 \\
180 & 0.442285 & 0.029380 & 0.626204 & 0.015607 & 0.183919 \\
195 & 0.441051 & 0.030692 & 0.607073 & 0.015303 & 0.166022 \\
210 & 0.479101 & 0.021480 & 0.609479 & 0.009988 & 0.130378 \\
225 & 0.504408 & 0.013063 & 0.612603 & 0.008711 & 0.108195 \\
240 & 0.540193 & 0.006546 & 0.610127 & 0.005120 & 0.069934 \\
255 & 0.560247 & 0.003389 & 0.608429 & 0.003717 & 0.048181 \\
270 & 0.570882 & 0.003129 & 0.613623 & 0.004150 & 0.042741 \\
285 & 0.576940 & 0.002854 & 0.619841 & 0.003353 & 0.042901 \\
300 & 0.557276 & 0.007146 & 0.631450 & 0.004642 & 0.074175 \\
315 & 0.586777 & 0.008492 & 0.644932 & 0.008333 & 0.058154 \\
330 & 0.561678 & 0.013438 & 0.636056 & 0.013531 & 0.074378 \\
345 & 0.586141 & 0.015938 & 0.639070 & 0.020192 & 0.052929 \\
360 & 0.586328 & 0.018221 & 0.628353 & 0.021333 & 0.042025 \\
\end{tabular}
\end{ruledtabular}
\end{table}

\subsection{Additional descriptive statistical robustness}

The primary paired configuration-level intervals reported in the main text are retained.
As a sensitivity analysis, we average matched MF--MB differences within each angle, location,
or Pauli block and resample entire blocks with replacement (100,000 resamples per analysis, 
NumPy seed 2026, independently reset for each grouping).
The groups are balanced within each angular dataset.  These procedures do not model independent 
calibration windows.  Table~\ref{tab:blocks} reports descriptive percentile
intervals and leave-one-block-out ranges.  The mean differences remain positive under every
listed single-block omission.  The small numbers of location and Pauli blocks
produce discrete bootstrap distributions and limit statistical inference.
These calculations do not establish independent hardware replication or architecture-only effects.

For the conventional tomography data, a separate conditional finite-shot diagnostic uses
$\widehat{\mathrm{Var}}(r_B)=(1-r_B^2)/4096$ under independent binomial measurements.
The corresponding plug-in conditional variance of an individual fidelity is
$\sum_B r_{t,B}^2(1-r_B^2)/(4\times4096)$.  Assuming independent shot noise across protocols
and configurations, the standard error of the matched 405-pair mean difference is 0.000538.
This quantity represents conditional finite-shot uncertainty, not configuration-level SEM or
calibration variability.  The accompanying numerical script and CSV files
also report the median, quartiles, SD, extrema, and positive/negative/tied counts of the matched
differences.

\begin{table}[t]
\caption{Additional block sensitivity of matched
angular differences. Bootstrap ranges are
descriptive 95\% percentile intervals, not
hardware-repetition intervals.}
\label{tab:blocks}
\centering
\small
\begin{ruledtabular}
\begin{tabular}{llrcc}
Dataset&Block&$n$&Bootstrap range&Leave-one-out range\\
\hline
Population&Angle&25&[0.038966, 0.072567]&[0.051616, 0.057655]\\
Population&Location&5&[0.036939, 0.073783]&[0.048625, 0.061991]\\
Population&Pauli&3&[0.037214, 0.081841]&[0.042121, 0.064435]\\
Angular tomography&Angle&25&[0.049667, 0.088496]&[0.063199, 0.070484]\\
Angular tomography&Location&5&[0.039070, 0.096985]&[0.059049, 0.078147]\\
Angular tomography&Pauli&3&[0.050567, 0.097101]&[0.053491, 0.076758]\\
\end{tabular}
\end{ruledtabular}
\end{table}

\begin{figure}[!htbp]
\centering
\includegraphics[width=0.75\textwidth]{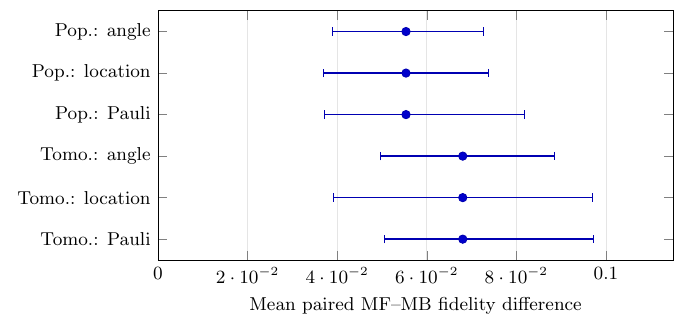}
\caption{Additional descriptive block-bootstrap
analysis using the same original angular population
and tomography datasets. Points represent the
paired mean; bars represent the block-specific
95\% percentile intervals from Table~\ref{tab:blocks}.}
\label{fig:block}
\end{figure}

\paragraph{Conventional MB population-data verification.} All 405 original IBM Runtime jobs were 
successfully retrieved, including 375 angular-state configurations and 30 complementary-state 
configurations.  The recovered counts reproduce all archived population fidelities at their 
reported numerical precision.  Circuit depth, two-qubit depth, CZ counts, and dynamic recovery 
structure were confirmed for every configuration. A routing-aware circuit-prefix audit verified
logical input preparation, encoded-qubit mapping, injected Pauli type, and intended error location
in all 405 circuits. All available historical measurement-count records (333 configurations) agree 
with the retrieved results. The remaining 72 records were recovered directly from the provider.
Historical calibration includes 8100 active-wire occurrences, with complete $T_1$ and readout-error
coverage and 7695/8100 (95\%) $T_2$ coverage.  Missing calibration values were excluded without
imputation.  All 54270 CZ occurrences have historical error and duration parameters.
The recovered mean angular population fidelity is 0.788112601, reproducing 0.788113 at the
reported precision.  The recovered mean depth, CZ count, and used-qubit
count are 192.777778, 134, and 20, respectively.  The mean historical $T_1$, $T_2$, readout error,
and multiplicity-weighted CZ error are 120.567913~$\mu$s, 66.802987~$\mu$s,
0.0300018, and 0.0486313, respectively. These results reproduce the previous aggregate
values without new quantum hardware executions. The prefix audit does not independently establish
the complete recovery channel of every submitted
native circuit.

\paragraph{Conventional MB tomography count verification.}
For conventional tomography, all 405 records per protocol contain three-basis counts.
One MB configuration ($R_y(300^\circ)$, injected $X$ at $q_8$) contained inconsistent counts in a
historical text log and the primary master table.  Two retrievals of the original IBM Runtime job
(\texttt{dbjsn08nceqs73akmjd0}) confirmed the master counts $(1703,2393)$, $(2455,1641)$, and
$(2213,1883)$ in the $X,Y,Z$ bases, respectively, giving $F_{\mathrm{state}}=0.593086$.
Circuit depths, CZ counts, and the physical logical-output qubit matched the archived records.
Although the serialized QPY hashes differed, direct comparisons of deserialized circuits
confirmed structural agreement. The historical alternative counts $(2043,2053)$, $(2021,2075)$, and $(1979,2117)$
give 0.492634.  The paired mean MF--MB difference is 0.066555
with the verified primary values, 0.066803 with the historical alternative, and 0.066595 with
the matched pair excluded.  The primary dataset and statistical conclusions
remain unchanged.

\section{Circuit specifications and reproducibility}
The nine-qubit Shor encoder applies $\mathrm{CX}_{0,3}$ and $\mathrm{CX}_{0,6}$, followed by Hadamard gates on
$q_0,q_3,q_6$ and two CX gates from each block leader to its remaining block qubits.
Figure~\ref{fig:shor_sequence} illustrates the common logical sequence of conventional MB and Exact MF
recovery, including encoding, inner recovery, inner decoding, phase recovery, outer decoding, and final
logical measurement.

The conventional tomography MB builder extracts adjacent parities $s_0=q_a\oplus q_b$ and
$s_1=q_b\oplus q_c$ into two initially reset ancillas per block.
The syndrome integers $s_0+2s_1=1,3,2$ select $X$ on $q_a,q_b,q_c$, respectively.
The ancillas are reset again after the conditional correction gates.
Inner block decoding precedes the same parity-and-correction sequence on the
Hadamard-transformed block leaders, followed by the inverse outer encoder.

Exact MF extracts the same adjacent parities coherently and implements the three syndrome
cases using CCX gates, with open controls realized by $X$ conjugation.
The archived Exact-MF builder retains four post-correction CX gates per block for reproducibility.
The four recovery blocks require 12 CCX gates and retain 16 post-correction CX gates in total, increasing
the coherent-resource cost and fault-enumeration count relative to a minimal implementation.
Figure~\ref{fig:shor_recovery_blocks} shows the corresponding gate-level MB and Exact MF recovery
blocks.  The decoded logical output is $q_0$; basis rotations $H$ and $S^\dagger$ followed by $H$
implement $X$ and $Y$ analysis, respectively.

The accompanying editable circuit atlas (included in the source ZIP) supplies gate
sequences, syndrome tables, and editable circuit diagrams for the modeled protocols.
The offline logical builders extracted from the archived conventional tomography scripts specify
their adjacent-parity construction separately from the reference dynamic MB simulation, which
uses a different syndrome convention.  The atlas's three-qubit common-core circuits are
not substitutes for the historical submitted native sequences.
The three-qubit archive preserves the original native-circuit exports and QPY evidence.

The recovered logical builders provide source-level evidence rather than a new verification of every
submitted native circuit.  The separately maintained private reproducibility
archive retains the original data and analysis packages underlying these checks.

\paragraph{Independent execution of archived circuit builders.} The original conventional MB and Exact-MF Shor
circuit-building functions were extracted without modifying their definitions, and source integrity
was verified before execution.  Exact state and measurement-branch evolution
(Python 3.12.2, Qiskit 2.4.1, NumPy 1.26.4) includes the original MB measurements, resets,
and conditional operations. For each architecture, 39 input preparations,
three single-qubit Pauli errors, and nine error locations give 1053 full-state and syndrome checks
and 3159 basis checks.  All syndrome checks pass, and all fidelity checks
exceed 0.9999.  The minimum fidelities for both architectures are
$F_{\mathrm{state}}^{\min}=0.9999999999999973$ and $F_{\mathrm{pop}}^{\min}=0.9999999999999969$.
All 54 normalized Choi-state tests (27 error--location cases per architecture)
pass, with $F_e^{\min}=0.9999999999999978$, $1-F_e^{\min}\approx2.22\times10^{-15}$,
and maximum Choi-matrix discrepancy $9.44\times10^{-16}$ for both architectures.
These results establish arbitrary-input logical-channel preservation under the ideal 
single-Pauli error model, rather than circuit-level fault tolerance or immunity to hardware noise.
This audit is distinct from the earlier extended rotation and reference-circuit tests.
No new QPU executions or IBM connections were required.

\subsection{Circuit diagrams and syndrome conventions}
\begin{figure}[t]
\centering
\includegraphics[width=.53\linewidth]{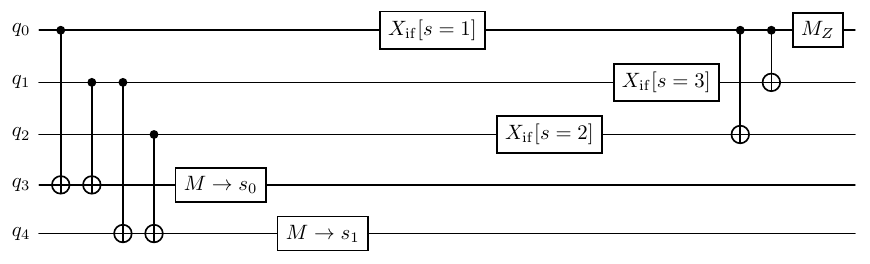}
\quad
\includegraphics[width=.43\linewidth]{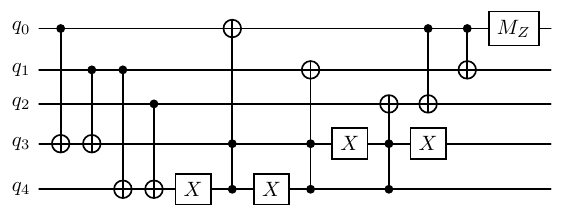}
\caption{Archived common-core three-qubit bit-flip syndrome extraction, correction and final decoding:
MB (top) and MF (bottom).  The corresponding preparation, encoding, and
phase-flip recovery circuits are provided in the accompanying complete circuit atlas.
The complete circuit atlas includes both phase-flip counterparts, conventional reference Shor circuits
and both decode-first variants; editable Quantikz sources and gate sequences accompany the project.}
\label{fig:circuits3}
\end{figure}

\begin{figure}[!htbp]
\centering
\includegraphics[width=.95\textwidth]{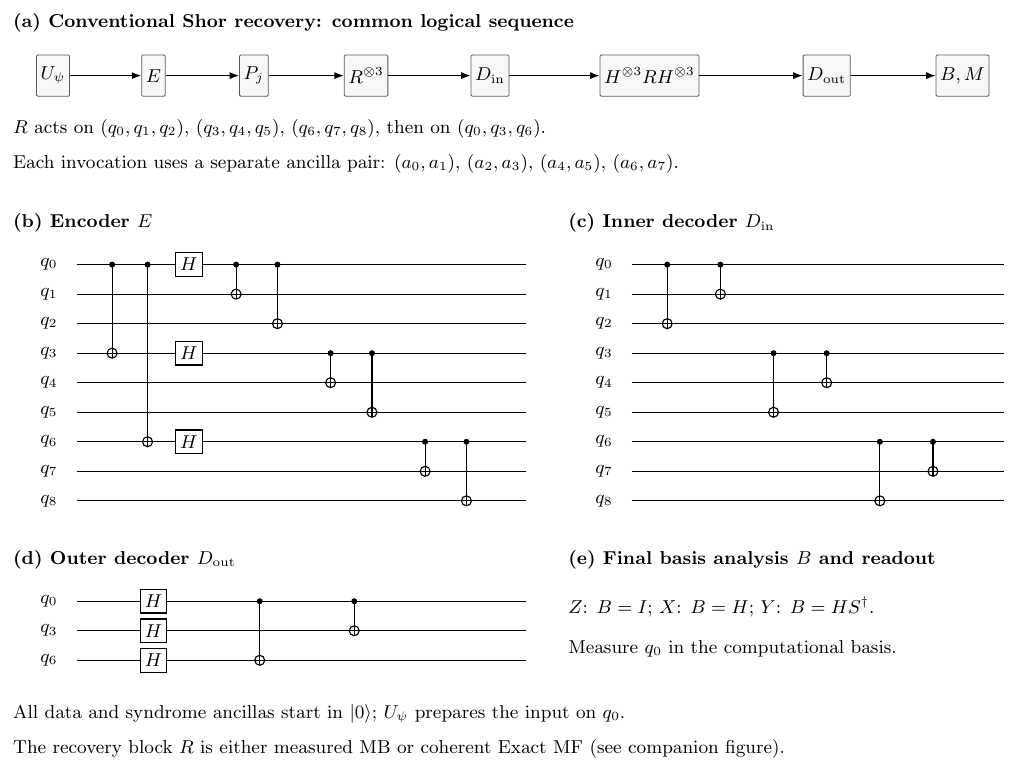}
\caption{\textbf{Conventional nine-qubit Shor recovery architecture.}
(a) Common logical sequence for conventional MB and Exact MF recovery.
(b) Nine-qubit Shor encoding circuit.  (c) Inner repetition-block decoding.
(d) Outer decoding following phase recovery.  (e) Final logical basis analysis and measurement.
The recovery block $R$ acts on the three inner repetition blocks and subsequently on the
Hadamard-transformed block leaders.  The corresponding MB and Exact MF recovery gates
are shown in Fig.~\ref{fig:shor_recovery_blocks}.  The diagrams represent logical circuit constructions,
not transpiled native hardware circuits.}
\label{fig:shor_sequence}
\end{figure}

\begin{figure}[!htbp]
\centering
\includegraphics[width=.95\textwidth]{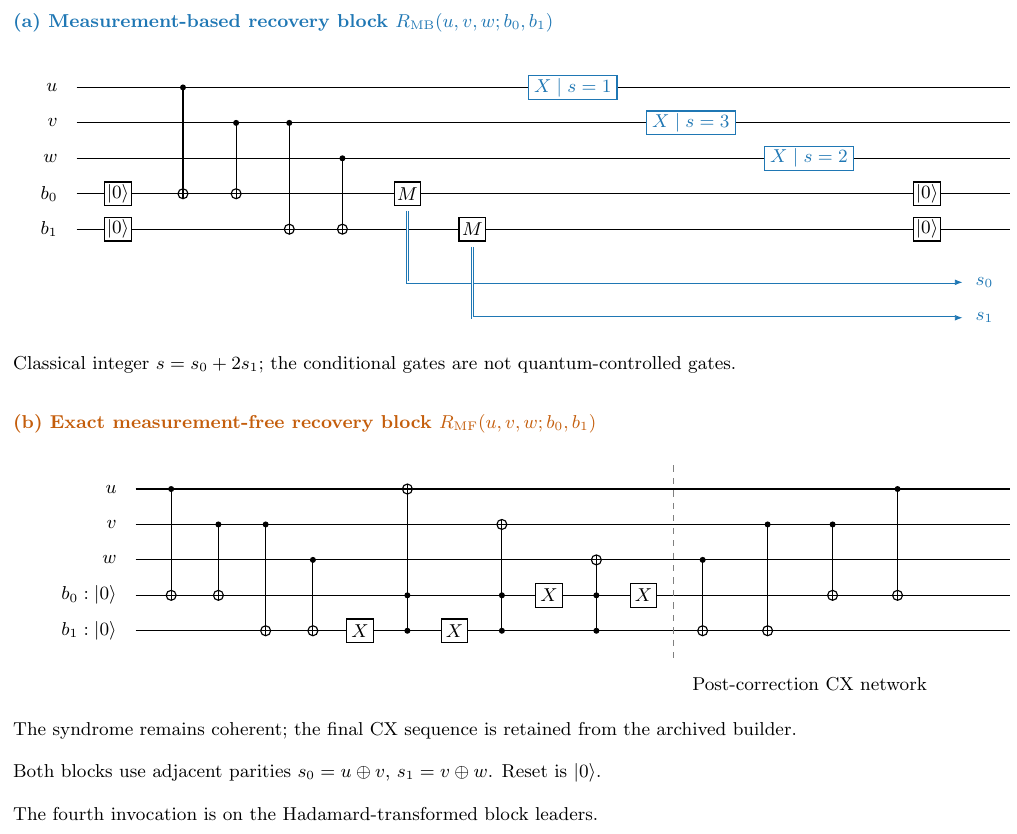}
\caption{\textbf{Gate-level conventional MB and Exact MF recovery blocks.}
(a) Measurement-based recovery using adjacent-parity extraction, intermediate syndrome measurements,
classically conditioned $X$ corrections, and ancillary resets.
(b) Exact measurement-free recovery using coherent syndrome extraction, three CCX gates, single-qubit
$X$ gates, and the post-correction CX sequence retained in the archived builder.
Both implementations use the adjacent parities $s_0=u\oplus v$ and $s_1=v\oplus w$.
Four invocations of these recovery blocks implement the conventional Shor recovery sequence.
The MF construction requires 12 CCX gates without intermediate measurement or reset.}
\label{fig:shor_recovery_blocks}
\end{figure}

The three-qubit logical diagrams in Fig.~\ref{fig:circuits3} illustrate the archived
common-core repetition builders. They illustrate the logical circuit constructions
rather than the individually transpiled and routed
hardware circuits. The reference MB Shor atlas uses a different parity convention from the conventional
tomography MB builder.  The latter is supplied as executable source
and is represented separately in Figs.~\ref{fig:shor_sequence} and \ref{fig:shor_recovery_blocks}.
These diagrams describe the archived logical construction rather than the complete routed
native hardware circuits.

\begin{figure}[!htbp]
\centering
\includegraphics[width=.95\linewidth]{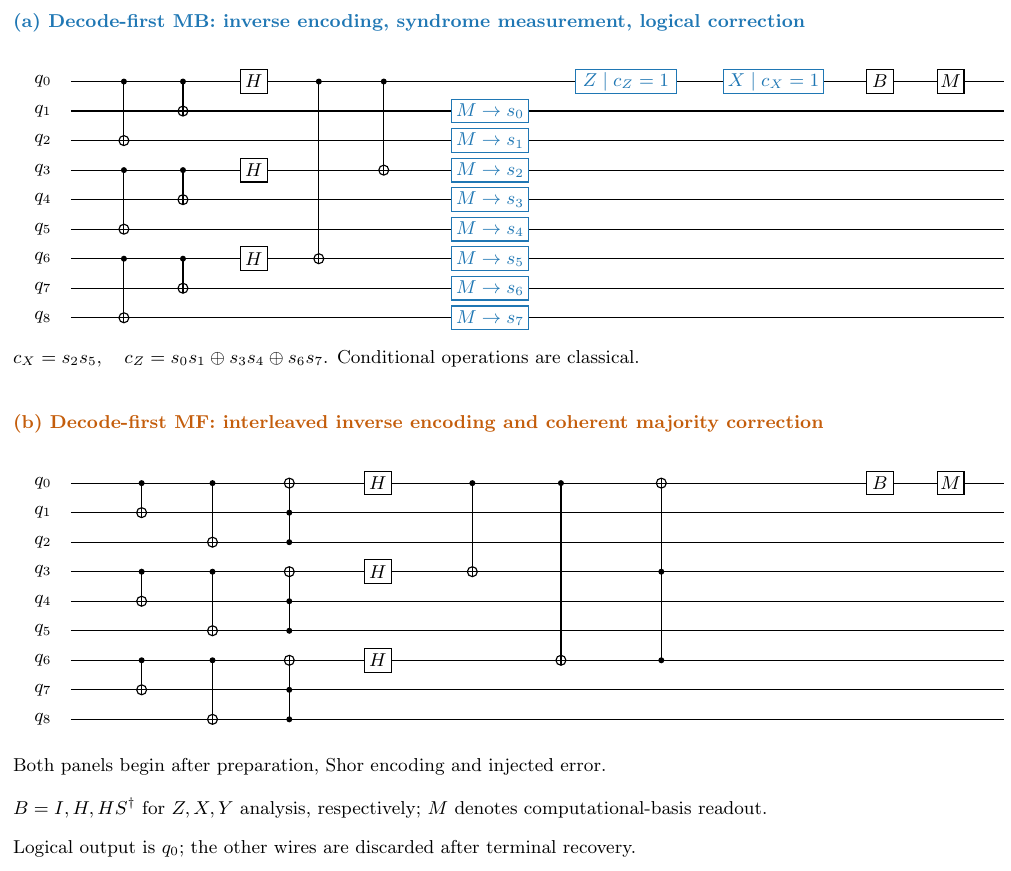}
\caption{\textbf{Gate-level decode-first MB and MF terminal recovery.}
(a) Measurement-based inverse decoding followed by measurement of the eight nonlogical wires and
classically conditioned logical Pauli correction.  (b) Measurement-free recovery interleaving inverse
encoding and coherent majority correction through four CCX gates.
Both panels begin after input preparation, Shor encoding, and physical-error injection.
The decoded logical output is $q_0$.  The remaining wires are discarded after terminal
recovery.  These circuits restore the unencoded logical state
rather than maintaining encoded protection for subsequent correction cycles.}
\label{fig:shor_decodefirst}
\end{figure}

Figure~\ref{fig:shor_decodefirst} illustrates the decode-first MB and MF constructions 
described in Sec.~S6.  The decode-first truth table (Table~\ref{tab:dftruth}) gives the decoded 
syndrome integer $s=\sum_{i=0}^7 2^i s_i$ and the required logical correction.
Equal syndrome integers for degenerate errors require the same logical action up to phase.
These values represent ideal syndrome predictions, not observed hardware syndrome histograms.

\begin{table}[t]
\caption{Decode-first ideal syndrome and correction truth table, all 27 single-Pauli error--location
cases.  Each error column gives the decoded syndrome integer $s$, residual logical Pauli $P_L$, and
the two-bit correction label $c_Xc_Z$.}
\label{tab:dftruth}
\centering
\small
\begin{ruledtabular}
\begin{tabular}{lrrrrrrrrr}
&\multicolumn{3}{c}{$X$}
&\multicolumn{3}{c}{$Y$}
&\multicolumn{3}{c}{$Z$}\\
Location
&$s$&$P_L$&$c_Xc_Z$
&$s$&$P_L$&$c_Xc_Z$
&$s$&$P_L$&$c_Xc_Z$\\
\hline
$q_0$&3&$Z$&$01$&39&$Y$&$11$&36&$X$&$10$\\
$q_1$&1&$I$&$00$&37&$X$&$10$&36&$X$&$10$\\
$q_2$&2&$I$&$00$&38&$X$&$10$&36&$X$&$10$\\
$q_3$&24&$Z$&$01$&28&$Z$&$01$&4&$I$&$00$\\
$q_4$&8&$I$&$00$&12&$I$&$00$&4&$I$&$00$\\
$q_5$&16&$I$&$00$&20&$I$&$00$&4&$I$&$00$\\
$q_6$&192&$Z$&$01$&224&$Z$&$01$&32&$I$&$00$\\
$q_7$&64&$I$&$00$&96&$I$&$00$&32&$I$&$00$\\
$q_8$&128&$I$&$00$&160&$I$&$00$&32&$I$&$00$\\
\end{tabular}
\end{ruledtabular}
\end{table}

\section{Ideal controls and extended logical validation}

The ideal three-basis audit comprises $39\times3\times9\times3=3159$ checks:
37 angular preparations from $0^\circ$ to $360^\circ$ in $10^\circ$ increments, two complementary states,
three Pauli errors, nine error locations, and three measurement bases.
The pass criterion is a squared population fidelity of at least 0.9999 in each measured basis.
The discrete Pauli controls cover 1053 configuration labels, repeating the bare-qubit baseline over
location labels and omitting error injection in the error-free control.

To distinguish active error correction from decoded-state preservation, we examine the logical 
action of physical Pauli errors under inverse encoding. The Clifford encoder maps a physical 
Pauli to a tensor product of logical and auxiliary Pauli operators, up to a global 
phase~\cite{Gottesman1997,NielsenChuang2010}.  After discarding the auxiliary degrees of freedom,
the target fidelity is $|\langle\psi|P_L|\psi\rangle|^2$.  For angular inputs, the corresponding 
fidelities are $1,\sin^2\theta,0,\cos^2\theta$ for $P_L=I,X,Y,Z$, respectively.
For example, a physical $X$ error on $q_0$ induces a residual logical $Z$ operator.
For the input $|\psi\rangle=\sqrt3|0\rangle/2+|1\rangle/2$,
the decoded output is $\sqrt3|0\rangle/2-|1\rangle/2$, giving $F_{\mathrm{pop},Z}=1$ but
$F_{\mathrm{state}}=1/4$.  The computational-basis populations remain unchanged
despite reversal of the relative phase. In contrast, a physical $X$ error on $q_1$ yields
logical $I$, preserving the decoded logical state without active recovery.

The residual-Pauli counts in Fig.~4(b) of the main text are $16,5,1,5$ for $I,X,Y,Z$, respectively.
The corresponding mean full-state fidelities over the 39 input preparations are
$1,18/39,2/39,19/39$, yielding
\begin{equation}
 \overline F_{\mathrm{state}}=
 \frac{16(39)+5(18)+2+5(19)}{1053}
 =\frac{811}{1053},\qquad
 \overline F_{\mathrm{pop},Z}=\frac{939}{1053}.
\end{equation}
These controls explain why inverse encoding without active recovery can preserve selected 
logical states and why population agreement alone does not establish successful quantum error 
correction.  The extended test includes identity and discrete Pauli errors as well as 
coherent rotations $R_\alpha(\delta)=\cos(\delta/2)I-i\sin(\delta/2)\sigma_\alpha$,
where $\alpha=x,y,z$ and $\delta\in\{15^\circ,30^\circ,60^\circ,90^\circ,180^\circ\}$.
The complete ensemble comprises $39[1+3(9)+3(5)(9)]=6357$ configurations per implementation.

Linearity of recovery over the correctable operator space explains the correction of these coherent
rotations~\cite{KnillLaflamme1997}.  Conventional Exact MF, reference MB, and both
decode-first architectures pass the extended ideal full-state fidelity threshold of 0.9999.
The bare and no-recovery expanded means are 0.687040 and 0.892114, respectively.
These higher means reflect the inclusion of identity operations and smaller rotation angles.
Averaged over the three rotation axes, the bare and no-recovery predictions are, respectively,
$1-(2/3)\sin^2(\delta/2)$ and $1-(242/1053)\sin^2(\delta/2)$.

Together, these tests establish ideal recovery correctness for the tested error ensemble while
distinguishing active correction from state preservation without recovery.
They do not establish fault tolerance against errors introduced within the recovery circuit.

\section{Circuit-level fault model}
Offline simulations use a custom sparse statevector engine with an amplitude cutoff of $10^{-12}$.
The original Exact-MF circuit contains 72 recovery gates (38 CX, 16 X, 12 CCX, and six H) and eight
syndrome-ancilla preparation locations. To characterize sensitivity to individual circuit faults, all 
$4^k-1$ nonidentity Pauli-product faults are injected individually after each modeled $k$-qubit 
operation. The total number of enumerated fault patterns is
\begin{align}
 N_{\mathrm{fault}}&=8(3)+6(3)+16(3)+38(15)+12(63)
 =1416 \,.
\end{align}
Logical-channel preservation is evaluated using entanglement fidelity~\cite{Schumacher1996,Nielsen2002},
\begin{equation}
 F_e=\langle\Phi^+|(I\otimes\mathcal E_L)
 (|\Phi^+\rangle\langle\Phi^+|)|\Phi^+\rangle,
\end{equation}
where $|\Phi^+\rangle=(|00\rangle+|11\rangle)/\sqrt2$ and $\mathcal E_L$ denotes the resulting logical
channel. A raw logical failure is defined by $F_e<1-10^{-9}$, without additional ideal recovery.
Preparation and decoding of the Bell input are noiseless in the recovery-only tests.

The raw logical failure counts are 8/24 for ancilla preparation, 13/18 for H, 0/48 for X,
182/570 for CX, and 208/756 for CCX. These correspond to 411 failures among the
1416 enumerated fault patterns, as summarized in Fig.~4(c) of the main text.
The unweighted failure fractions characterize circuit sensitivity to the enumerated faults,
rather than physical fault probabilities.
With uniformly sampled allowed faults at each operation location, the leading-order coefficient
is
\begin{equation}
 A=\sum_{\ell=1}^{L}\frac{1}{M_\ell}
 \sum_{f=1}^{M_\ell}(1-F_e^{(\ell,f)}).
\end{equation}
Here, $L$ is the number of modeled operation locations, $M_\ell$ is the number of allowed
fault patterns at location $\ell$, and $F_e^{(\ell,f)}$ is the logical entanglement
fidelity associated with fault pattern $f$ at that location.

The recovery-only coefficients are $A_{\mathrm{MB}}=17.133333$ and $A_{\mathrm{MF}}=22.434921$,
whereas the full modeled-circuit coefficients are $30.666667$ and $32.234921$, respectively.
CX faults contribute approximately $54.1\%$ of the MF recovery coefficient.
The stochastic simulations use $p\in\{0,0.001,0.003,0.01,0.03\}$, with 2000 trajectories per point 
and seed 2026. The reference MB model additionally includes classical measurement-outcome flips, 
post-reset $X$ faults, and Pauli faults after executed conditional operations. Unexecuted conditional 
operations do not introduce gate faults.
The mean logical entanglement infidelity and its SEM are $N^{-1}\sum_j(1-F_{e,j})$ and
$s_\epsilon/\sqrt{N}$, respectively, where $N$ denotes the number of trajectories
and $s_\epsilon$ is the sample standard deviation of the trajectory-level entanglement infidelities.
At $p=0.001$, the MF/MB recovery-only infidelities are 0.0225/0.0160, increasing
to 0.1905/0.1710 at $p=0.01$.  These results are summarized in Fig.~4(d) of the main text.
The nonzero leading-order coefficients demonstrate sensitivity to individual internal faults under
the specified stochastic fault model.  The larger Exact-MF coefficient indicates greater
first-order sensitivity than reference MB under this model, rather than predicting the relative
performance of the corresponding hardware implementations.
These first-order sensitivities do not establish formal fault tolerance~\cite{Gottesman1998,Aliferis2006}
or a quantitative device-specific noise model. Ideal correction of pre-existing physical errors
must therefore be distinguished from suppression of faults introduced within the recovery circuit.

\section{Decode-first implementation and statistics}
The nine data qubits are grouped into three repetition blocks, $(q_0,q_1,q_2)$, $(q_3,q_4,q_5)$, and
$(q_6,q_7,q_8)$.  For each block $(q_a,q_b,q_c)$, the coherent decoder applies $\mathrm{CX}(q_a,q_b)$ and
$\mathrm{CX}(q_a,q_c)$, followed by $\mathrm{CCX}(q_b,q_c;q_a)$.  After Hadamard gates on the block leaders,
the outer repetition decoder uses two additional CX gates and one CCX gate.
The audited coherent decoder therefore uses eight CX, three H, and four CCX gates, with a logical depth of seven.
In the MB decoder, inverse encoding precedes measurement of the eight nonlogical wires.
With $s_i$ denoting the measurement outcome of $q_{i+1}$, the required logical correction
is $X^{c_X}Z^{c_Z}$, where
\begin{equation}
 c_X=s_2s_5,\qquad
 c_Z=s_0s_1\oplus s_3s_4\oplus s_6s_7.
\end{equation}
The two Pauli corrections may be applied in either order because they differ only by a global phase
within each measured syndrome branch. The main-text implementation applies $X^{c_X}$ followed by
$Z^{c_Z}$. The MB circuit contains eight syndrome measurements, zero resets, and two conditional
branches.  Its complete encode--error--decode circuit contains 16 CX and six H gates, with a logical
depth of 15. The truth-table audit verifies all 27 single-Pauli error--location mappings.
Both decode-first implementations pass all 3159 basis tests and the extended 6357-configuration full-state tests.
A distinct preliminary hardware comparison for input $|0\rangle$ and injected $Z$ on $q_4$
improves full-state fidelity from 0.705322 to 0.897217 while reducing $Z$-basis depth
from 371 to 87, two-qubit depth from 143 to 27, and CZ count from 307 to 53.
This remains a single-configuration comparison and is distinct from the main six-state benchmark.

\paragraph{Coherent combinations of correctable errors.}
For an error operator $E=\sum_j c_j E_j$ in the correctable operator span, inverse encoding gives
\begin{equation}
 U_{\mathrm{enc}}^\dagger E U_{\mathrm{enc}}
 |\psi\rangle|0\rangle^{\otimes8}
 =
 \sum_j c_j e^{i\gamma_j}
 P_j|\psi\rangle|s_j\rangle.
\end{equation}
Here, $P_j$ denotes the residual logical Pauli operator, $|s_j\rangle$ denotes the corresponding
decoded syndrome state, and $\gamma_j$ accounts for the associated phase.
For a correctable syndrome, all associated logical Pauli operators agree up to phase. The coherent 
terminal recovery operator is given by
\begin{align}
 U_{\mathrm{DF}}= \sum_s P_s^\dagger\otimes |s\rangle\langle s| \,.
\end{align}
This yields a product of the restored logical
state $|\psi\rangle$ and a syndrome state
proportional to
\[
 \sum_j c_j e^{i\tilde\gamma_j}|s_j\rangle,
\]
normalized conditional on the error branch. The phases include the syndrome-dependent
correction. Consequently, the logical output is preserved for arbitrary inputs and coherent combinations
of errors within the correctable operator span, consistent with the quantum error-correction
conditions~\cite{KnillLaflamme1997}. This establishes an ideal terminal recovery
argument rather than protection against faults introduced within decoding or recovery.
Inverse-encoding-based coherent recovery has precedent~\cite{Reed2012}; the contribution here
is the tested Shor-code construction and comparative evaluation of implementation
resources and logical-state fidelity.

\paragraph{Ideal controls and six-state benchmark statistics.} For the main six-state benchmark, the C1
equal-Pauli bare-qubit control has an ideal pure-state mean fidelity of $1/3$ for every input.
For C3 at encoded location $q_2$, the injected $X,Y,Z$ errors map to residual logical operators
$I,X,X$, respectively.  The corresponding ideal logical channel is
\begin{align}
 \mathcal E_3^{\mathrm{id}}(\rho) =\rho/3+2X\rho X/3,
\end{align}
with ideal full-state fidelity
\begin{align}
 F_3^{\mathrm{id}}(\theta,\phi) =1/3+(2/3)\sin^2\theta\cos^2\phi.
\end{align}
The ideal six-state mean is $5/9$.  Both $X$ eigenstates are preserved under this
channel, whereas the other cardinal states are not fully preserved.
This explains why selected logical inputs can retain high fidelity without active recovery.
All 120 linear tomography states in this campaign are positive semidefinite without
positivity projection. The full-state SDs for C0--C7 are
0.002765, 0.479990, 0.011344, 0.415594, 0.118856, 0.081421, 0.135541, and 0.042123,
respectively.  Paired mean differences are calculated using
\begin{align}
 \Delta_{ab} =6^{-1}\sum_{j=1}^{6} \left(\overline F_{a,j}-\overline F_{b,j}\right),
\end{align}
where $\overline F_{a,j}$ denotes the mean
fidelity of protocol $a$ within logical-state
block $j$.
The three error configurations are averaged
within each state, and the six state blocks
are resampled 10,000 times using seed 42.
The archived intervals for C5--C4, C6--C4,
C7--C5, and C7--C6 are, respectively,
$[0.048584,0.194173]$,
$[0.180705,0.240980]$,
$[0.192627,0.240017]$, and
$[0.065701,0.193210]$,
with mean differences of
0.120755, 0.207275, 0.216973, and 0.130452.
These intervals are descriptive of the sampled
state ensemble because the input state and
hardware job are linked by design.

\paragraph{Comparisons with the no-recovery control.} The original archived paired analysis also
compares all four active-recovery protocols with the no-recovery control C3. The mean differences 
for C4--C3, C5--C3, C6--C3, and C7--C3 are $-0.030748$, 0.090007, 0.176527, and 0.306980, respectively.
The corresponding archived 95\% state-block percentile-bootstrap intervals are $[-0.148736,0.081665]$,
$[-0.082153,0.260295]$, $[0.053358,0.299452]$, and $[0.123332,0.489719]$, respectively.
The intervals include zero for both conventional recovery implementations but remain positive
for both decode-first implementations. Within the sampled six-state ensemble, C7 achieves the largest 
mean fidelity improvement relative to the no-recovery control. These results characterize the tested 
hardware implementations and do not establish independent calibration-window reproducibility or
architecture-only causal effects.

\paragraph{Recovery ordering and recovery mechanism.} The four active-recovery protocols form 
a descriptive $2\times2$ comparison of recovery ordering and mechanism. The configuration-level mean 
differences, calculated before rounding, are
\begin{align}
\begin{aligned}
 \mathrm{C6-C4}&=0.20727539,\\
 \mathrm{C7-C5}&=0.21697320,\\
 \mathrm{C5-C4}&=0.12075467,\\
 \mathrm{C7-C6}&=0.13045247.
\end{aligned}
\end{align}
All paired contrasts are calculated before rounding. Small last-digit differences may arise when
subtracting the displayed protocol means in main-text Table~III. The C7--C3 difference is 0.306980 
to six decimals. The interaction contrast is defined as
\begin{align}
 (\overline F_7-\overline F_5) - (\overline F_6-\overline F_4),
\end{align}
which is approximately 0.009698. Within the tested hardware ensemble, the mean
fidelity improvements associated with recovery ordering exceed the corresponding differences
associated with recovery mechanism.  These contrasts compare realized circuits
rather than independently isolated causal factorial effects.
In an additional analysis of the original 18 matched configurations, the three error
differences are averaged within each of the six logical-state blocks.
Resampling six blocks with replacement 10,000 times (seed 42, reset independently
for each contrast) gives a descriptive interaction interval $[-0.032308,0.046984]$
and a C7--C3 interval $[0.123332,0.489258]$.
The interaction interval includes zero, which does not establish absence of interaction
or statistical equivalence. These additional intervals use a fresh resampling stream.
The original archived C7--C3 interval $[0.123332,0.489719]$ reported in the main
text and the other primary archived intervals are retained unchanged.
The population metric reported for C0--C7 uses only $Z$-basis counts.
Its reconstruction from all 120 original measurement triples agrees with the archived
values to numerical precision. In particular, balanced computational-basis
targets can exhibit high population fidelity even when the full logical state is not
preserved.  This distinction motivates full-state tomography
when comparing the logical performance of different recovery implementations.

\section{Hardware resources and calibration}

Table~\ref{tab:hardware_resources} summarizes the
native circuit resources and timing diagnostics
for all eight protocols (C0--C7) in the six-state
hardware benchmark.
These metrics characterize the submitted transpiled
circuits, including coherent gate resources,
physical-qubit requirements, and dynamic-control
operations.

\begin{table}[t]
\caption{Native resource and timing diagnostics
for C0--C7.
$D$ is circuit depth,
$D_{2q}$ is top-level two-qubit depth,
$N_{\mathrm{instr}}$ is the recursive structural
instruction count,
$n_{\mathrm{phys}}$ is the number of used
physical qubits,
$M_s$ is the intermediate syndrome measurement
count,
$R$ is the reset count, and
$B$ is the conditional instruction count.
Each circuit includes a final logical measurement.}
\label{tab:hardware_resources}
\centering
\small
\begin{ruledtabular}
\begin{tabular}{lrrrrrrrrr}
&$D$
&$D_{2q}$
&$N_{\mathrm{CZ}}$
&$N_{\mathrm{instr}}$
&$n_{\mathrm{phys}}$
&$M_s$
&$R$
&$B$
&$W_{\mathrm{cal}}$ ($\mu$s)\\
\hline
C0&6.00&0&0&6.00&1&0&0&0&2.738\\
C1&7.33&0&0&7.33&1&0&0&0&2.762\\
C2&82.83&32&43&184.00&12&0&0&0&8.470\\
C3&84.17&32&43&185.33&12&0&0&0&8.494\\
C4&168.17&62&123&520.33&17&8&16&12&85.178\\
C5&426.17&150&317&1356.33&17&0&0&0&46.818\\
C6&89.17&32&43&199.33&12&8&0&2&30.074\\
C7&131.17&42&76&334.33&12&0&0&0&13.258\\
\end{tabular}
\end{ruledtabular}
\end{table}

\paragraph{Historical three-qubit calibration.} The historical calibration analysis for the three-qubit benchmark focuses on 48 matched May bit-flip jobs: 24 MB jobs on \texttt{ibm\_fez} and 24 MF
jobs on \texttt{ibm\_marrakesh}.  The historical mean coherence times for (MB, MF)
are $T_1=(176.88,208.79)~\mu$s and $T_2=(167.61,187.72)~\mu$s.
The corresponding weighted CZ errors are $(0.001964,0.001409)$, and the final logical-output
readout errors are $(0.011353,0.010590)$. These calibration statistics describe the restricted
historical subset rather than the complete three-qubit hardware ensemble and are distinct
from the full-ensemble resource means.

\paragraph{Conventional nine-qubit calibration.} Both conventional logical constructions allocate
17 circuit qubits, comprising nine data qubits and eight syndrome ancillas. In the population campaign,
the transpiled MB and Exact-MF circuits use 20 and 17 physical qubits, respectively, reflecting routing
and compilation requirements. The corresponding historical mean coherence times
for (MB, Exact MF) are $T_1=(120.57,126.37)~\mu$s and $T_2=(66.80,74.48)~\mu$s,
with readout errors of $(0.0300,0.0137)$ and CZ-multiplicity-weighted errors of
$(0.0486,0.0068)$.
For the independent conventional tomography campaign, the corresponding historical means are
$T_1=(146.39,141.10)~\mu$s, $T_2=(91.20,83.13)~\mu$s, readout errors of $(0.01117,0.01657)$, and
weighted CZ errors of $(0.002185,0.001986)$.  The logical-output physical qubits 91 and 93
have coherence times $T_1=(156.13,159.59)~\mu$s and $T_2=(21.86,128.01)~\mu$s.
These output-qubit calibration values are distinct from the ensemble-averaged physical-qubit
coherence times. The mean tomography execution-span durations of 4.615 and 4.608 s represent job-level
intervals rather than individual circuit runtimes.  CZ errors and durations are associated with
physical links and weighted by occurrence multiplicity.  The quantity $1-\epsilon_{\mathrm{CZ}}$ is a
local calibration proxy rather than an end-to-end logical fidelity~\cite{Magesan2012,Hashim2021,Winick2023}.

\paragraph{Decode-first hardware resources and timing.} For the six-state benchmark, historical properties
retrieved from the six Runtime jobs contain 4068 circuit--physical-qubit calibration records
and 143982 structural operation records, including 33282 CZ occurrences.
Repeated operation occurrences do not represent independent calibration measurements.
The calibrated operation durations are 36 ns for X/SX, 68--69 ns for CZ,
2684 ns for measurement, and 2720 ns for reset.
To characterize the structural timing cost, we define the calibrated operation-duration sum
\begin{equation}
 W_{\mathrm{cal}}(c)=
 \sum_{j\in G_c^{\mathrm{known}}}t_j^{\mathrm{cal}},
 \label{eq:duration_sum}
\end{equation}
where $G_c^{\mathrm{known}}$ includes operation occurrences with known calibrated durations,
including conditional-branch contents but excluding control-flow nodes. Parallel operations are counted 
separately, conditional branches may not execute in every shot, and classical feedback latency remains 
unresolved.  Consequently, $W_{\mathrm{cal}}$ represents a structural operation-duration sum rather than
scheduled circuit runtime. Intermediate measurements and resets in C4 contribute 64.992~$\mu$s to 
this sum. The six jobs consumed 426 billed quantum seconds in total, without established 
protocol-specific billing. The calibrated operation-duration sum, scheduled circuit runtime, and billed 
quantum execution time therefore represent distinct quantities and should not be interpreted interchangeably.

\paragraph{Logical-state purity and Bloch-vector diagnostics.} The bare-error control C1 retains 
a mean purity of 0.990100 despite low target fidelity, consistent with nearly pure but incorrectly
oriented logical states. For conventional MB (C4) and Exact MF (C5), the mean Bloch-vector lengths 
are 0.212088 and 0.278265, respectively, with corresponding mean purities of 0.529951 and 0.550848.
For decode-first MF (C7), the mean Bloch-vector length and mean purity increase to 0.708365
and 0.754202, respectively.  For a Bloch vector $\mathbf r$, the state purity is
\begin{align}
 \mathcal P=\operatorname{Tr}(\rho_L^2) =\frac{1+\|\mathbf r\|^2}{2}.
\end{align}
For a pure target, the corresponding full-state fidelity is
\begin{align}
 F_{\mathrm{state}} =\frac{1+\|\mathbf r\|\cos\alpha}{2},
\end{align}
where $\alpha$ denotes the angle between the reconstructed and target Bloch vectors. These 
expressions distinguish Bloch-vector contraction from directional mismatch. Mean purity depends 
on the mean squared Bloch-vector norm rather than the square of the mean norm. The higher C7 
fidelity is therefore accompanied by reduced reconstructed state mixing within the tested hardware 
ensemble.

\paragraph{Calibration context of the six-state benchmark.} C4 and C5 share mean physical-qubit 
coherence times of $T_1=189.68~\mu$s and $T_2=116.06~\mu$s, whereas C6 and C7 share $T_1=164.69~\mu$s 
and $T_2=105.69~\mu$s. The weighted CZ errors for C4--C7 are 0.1824\%, 0.1912\%, 0.1734\%, and
0.1844\%, respectively.  The final logical readout error is 0.5391\%
for all protocols. The intermediate syndrome readout errors are 2.4096\% for C4 and 4.5553\% for C6.
The improved C7 logical-state fidelity is not accompanied by longer ensemble-averaged
physical-qubit coherence times.  These calibration quantities provide context
for the realized hardware implementations but do not uniquely identify causal microscopic
noise mechanisms.

\section{Reproducibility scope and record preservation}
The research archive contains the experimental data, submitted-circuit records, historical 
calibration metadata, simulation results, and analysis codes supporting the main text and 
this Supplemental Material.  From it we provide a reproducibility package with curated
measurement-count tables, aggregate numerical results, logical circuit builders, editable 
circuit diagrams, and verification scripts.  The circuit builders generate the logical 
circuits for conventional MB, Exact MF, and both decode-first Shor recovery implementations.
They do not reproduce the native circuits submitted to the hardware, which also depend on 
transpilation, routing, and the backend conditions at the time of execution.  The package 
also documents the provenance of each data source and the limitations of the archive.
Credentials, account metadata, and local file paths have been removed.

The verification scripts recompute the numerical results for which archived records are 
available and require no further hardware runs.  For the MB population data set, we use 
the fidelity values as originally archived.  Sections~S2 and S3 describe how the archived 
jobs and circuit builders were checked.  The sensitivity analyses test statistical robustness 
within the measured ensembles and do not establish reproducibility across independent
hardware runs. Access to the data and codes is described in the Data Availability
section of the main text.

\bibliographystyle{apsrev4-2}
\bibliography{suppl_references}